\documentclass[11pt]{amsart}

\usepackage[T1]{fontenc}
\usepackage[utf8]{inputenc}
\usepackage{microtype}
\usepackage{amsmath,amssymb,amsthm,mathtools,mathrsfs}
\usepackage{enumitem}
\setlist[enumerate,1]{label=(\roman*),leftmargin=3.5em,labelwidth=2.2em,labelsep=.65em,align=right,itemsep=.15em}
\usepackage{booktabs}
\usepackage{tikz}
\usepackage{geometry}
\usepackage[colorlinks=true,linkcolor=blue,citecolor=blue,urlcolor=blue]{hyperref}
\usepackage[nameinlink,noabbrev]{cleveref}

\hypersetup{
  pdftitle={Ground-Sound Normative Completion: A Model-Parametric Formalism for Normative Closure and Many-Dimensional Sensitivity},
  pdfauthor={Francesco Perrone},
  pdfkeywords={normative completion, normative closure, ground-soundness, model-parametric formalism, agentic misalignment}
}

\theoremstyle{definition}
\newtheorem{definition}{Definition}[section]
\newtheorem{assumption}[definition]{Assumption}

\newtheorem{remark}[definition]{Remark}
\newtheorem{caution}[definition]{Caution}
\newtheorem{example}[definition]{Example}
\theoremstyle{plain}
\newtheorem{theorem}[definition]{Theorem}
\newtheorem{lemma}[definition]{Lemma}
\newtheorem{proposition}[definition]{Proposition}
\newtheorem{corollary}[definition]{Corollary}

\newcommand{\Ctx}{\mathcal C}
\newcommand{\Out}{\mathcal R}
\newcommand{\Cont}{\mathcal Z}
\newcommand{\FinPow}{\mathcal P_{\mathrm{fin}}}
\newcommand{\End}{\mathsf E}
\newcommand{\Genv}{\mathsf G}
\newcommand{\Model}{\mathcal M}
\newcommand{\Norm}{\mathsf N}
\newcommand{\Rel}{\mathrm{Rel}}
\newcommand{\Grd}{\mathrm{Grd}}
\newcommand{\Cn}{\mathrm{Cn}}
\newcommand{\den}{\delta}
\newcommand{\dom}{\operatorname{dom}}
\newcommand{\NC}{\mathsf{NC}}
\newcommand{\GS}{\mathsf{GS}}
\newcommand{\GC}{\mathsf{GC}}
\newcommand{\IC}{\mathsf{IC}}
\newcommand{\MRC}{\mathsf{MRC}}

\newcommand{\Th}{\mathrm{Th}}
\newcommand{\proves}{\vdash}
\newcommand{\satisfies}{\models}

\newcommand{\rank}{\operatorname{rank}}
\newcommand{\Int}{\mathcal I}
\newcommand{\Alt}{\mathrm{Alt}}
\newcommand{\Sel}{\mathrm{Sel}}

\newcommand{\Spec}{\sigma}

\newcommand{\MDS}{\mathsf{MDS}}
\newcommand{\IA}{\mathsf{IA}}
\newcommand{\Pass}{\mathsf{Pass}}
\newcommand{\NV}{\mathsf{NV}}
\newcommand{\Adq}{\mathsf{Adq}}

\newcommand{\AATS}{\mathbb A}
\newcommand{\Act}{\mathrm{Act}}
\newcommand{\Ag}{\mathrm{Ag}}

\newcommand{\doN}{\mathrm{do}}
\newcommand{\cf}{\mathrm{cf}}
\newcommand{\val}{\nu}
\newcommand{\better}{\mathrm{better}}
\newcommand{\worse}{\mathrm{worse}}
\newcommand{\ASone}{\mathrm{AS}_1}
\newcommand{\AStwo}{\mathrm{AS}_2}
\newcommand{\ASthree}{\mathrm{AS}_3}
\newcommand{\Init}{\mathrm{Init}}
\newcommand{\Trans}{\mathrm{Trans}}
\newcommand{\CFTrans}{\mathrm{CFTrans}}
\newcommand{\SameLen}{\mathrm{SameLen}}
\newcommand{\Better}{\mathrm{Better}}
\newcommand{\Worse}{\mathrm{Worse}}
\newcommand{\Aud}{P}
\newcommand{\Schema}{\mathbf R}

\title[Ground-Sound Normative Completion]{Ground-Sound Normative Completion\\[1em]
\large A Model-Parametric Formalism for Normative Closure and Many-Dimensional Sensitivity}
\author[Francesco Perrone]{Francesco Perrone\textsuperscript{\MakeLowercase{a,b}}}
\date{}
\makeatletter
\let\GSNC@originalsetauthors\@setauthors
\def\@setauthors{%
  \GSNC@originalsetauthors
  \vspace{0.6em}%
  {\centering\footnotesize\itshape\setlength{\parskip}{0.15em}%
    \textsuperscript{a}School of Computing Science, University of Glasgow, Glasgow, United Kingdom\par
    \textsuperscript{b}School of Geographical \& Earth Sciences, University of Glasgow, Glasgow, United Kingdom\par}%
}
\makeatother

\usepackage{setspace}
\begin{document}

\begin{abstract}
This paper develops a model-parametric formalism for \emph{normative completion} and the closure conditions under which endorsed normative contents remain grounded. A generic completion mechanism supplies outputs in contexts; a normative interpretation assigns those outputs contents such as goals, evaluations, permissions, responsibilities, and practical commitments. A grounding environment specifies contextual relevance, model-relative grounding, and a closure operator over such contents. The contribution lies in the joint architecture: it distinguishes normative completeness (a weak coverage condition), ground-soundness (grounding of endorsed content), ground-closure (grounding preserved through the specified closure operation), and internal ground-closure of the environment, and establishes their relations. It also characterises when grounding cannot be determined from a reduced representation. Many-dimensional sensitivity identifies this failure of determination, with a local counterfactual special case for contents whose grounding depends on structured alternatives rather than solely on realised observations. The framework neither prescribes a moral theory nor reduces normativity to constraints, and counterfactual semantics is not assumed in general. A finite value-based action model, a scheme calculus, and database representations illustrate how the abstract conditions may be instantiated and where information can be insufficient. The individual elementary implications are not claimed as new mathematical techniques; their coordinated use specifies model-relative normative closure across formal and computational systems. Motivated in part by value-based practical argumentation and simulated agentic-misalignment cases involving tool-using language models, the framework separates interpretable, grounded commitments from merely emitted continuations; it does not certify deployment safety. The counterfactual special case permits a restricted Lewis--Stalnaker-style selection interpretation under explicit assumptions; it is not a premise of the general framework.
\end{abstract}

\maketitle
\tableofcontents
% \linenumbers
% \modulolinenumbers[5]
\setstretch{1.15}

\section{Orientation}
A system need not speak in moral terms to undertake a normatively significant commitment. A proof procedure may return a formula, a database may recommend an action, and an agent may adopt a goal or propose a tool call. The object studied here is what a completion system \emph{endorses} in a context, once its output has been interpreted as a content. It is a \emph{normative completion} when that content is relevant to a practical or evaluative question. \emph{Normative closure} asks what happens next: whether the contents generated from those endorsements by the specified model's consequence operation remain among the contents that the same model regards as relevant and grounded.

The problem took shape in the study of value-based practical argumentation and in response to agentic-misalignment stress tests, where language-model agents in hypothetical organisational scenarios sometimes pursued assigned objectives through prohibited conduct, including blackmail or disclosure of sensitive information \cite{LynchEtAl2025}. These findings are not themselves tests of normative completion. They sharpen the formal question of what a system commits itself to and what would ground such a commitment, as distinct from its ability to generate or execute a continuation.

The purpose of this paper is to give a \emph{model-parametric formalism for normative closure}. The aim is to specify when the contents endorsed by a completion mechanism belong to the grounded normative domain of a chosen model, and when the consequences generated from those contents remain within that same domain. The distinction between a normative completion and a grounded normative completion is necessary for this purpose, but it is not the paper's entire object. It supplies the first separation on which the subsequent conditions of coverage, soundness, and closure depend. The proposed contribution is their model-parametric organisation, together with an account of the information needed to determine them. The elementary non-determination argument supports this architecture; it is not advanced as a new theorem of logic.

The framework is \emph{model-parametric}: it does not select a moral theory, a value ontology, a causal semantics, or a database schema. Instead, it separates two questions that must not be collapsed. One asks whether a completion is justified \emph{under} a specified grounding model; the other asks whether that model deserves to be used for the normative domain at issue. The first is formalised here. The second may involve philosophical argument, empirical inquiry, institutional legitimacy, or legal interpretation, and cannot be discharged by the first.

Related formal work already supplies normative semantics and verification methods, but it operates at distinguishable interfaces. LogiKEy takes an ethical or legal theory expressed in a logical embedding as an input to formal reasoning; SLEEC takes norm-governed requirements and a system model as inputs to specification and conformance checks; algebraic input/output logic studies the rules and closure operations by which normative outputs are derived \cite{BenzmuellerParentTorre2020,GetirYamanEtAl2025,Farjami2026}. The present proposal does not replace these methods or assert that they lack grounding. The common interface proposed here takes an interpreted endorsement mechanism and a \emph{separately specified} grounding environment as arguments. It then distinguishes the content endorsed, the model-relative domain supporting that content, and the information that a restricted verifier actually sees. A normative logic, a requirements calculus, or a transition model may supply the environment, while the system evaluated remains a separate argument of the tests. This is a proposed coordination of proof obligations, rather than a new complete logic for norms. Work on logic as normative modelling is relevant to this separation of formal representation and interpretative practice \cite{DeBenedettoOsta2026}.

The distinction can be stated along four axes without suggesting that these axes are absent from existing formalisms. The \emph{tested object} here is a completion system's endorsed outputs, rather than solely a normative theory or a system specification. Its \emph{normative interpretation} is the explicitly declared denotation map from outputs to typed contents. Its \emph{consequence component} is the specified closure operator on those contents, against which ground-closure is checked. Its \emph{information condition} asks whether the verdict is determined by the representation exposed to a verifier. LogiKEy, SLEEC, and input/output logics may supply substantive parts of these interfaces; the claimed contribution is to expose their interaction as separate proof obligations, not to show that prior frameworks are incapable of encoding them.

This distinction has contemporary practical significance without deriving its content from contemporary technology. Studies of agentic misalignment report failures in simulated organisational settings; primary reports on monitoring and tool-using agents document the difficulty of observing and constraining behaviour through incomplete traces and interfaces \cite{LynchEtAl2025,OpenAIMonitor2026,METR2026}. These observations do not, on their own, establish failures of normative completion. They make it important to ask which normative claims an agent \emph{endorses}, which representation a verifier can inspect, and what grounds the claims it is asked to accept. An agent's ability to modify operational state or monitoring interfaces presents a further complication: a model-relative verdict cannot license a system to substitute a different grounding environment mid-evaluation and then claim success under the original one.

The distinction between specified grounds and their availability also matters beyond immediate implementation choices. In its registration statement of 26 October 2026 and amendment of 2 November 2026, Anthropic discusses risks arising when capability development outruns the means of evaluating safety and alignment, and describes limitations in its own ability to measure possible acceleration \cite{AnthropicS1_2026,AnthropicS1A_2026}. These are the company's risk disclosures and forward-looking assessments, not established predictions about the capabilities of future models. Their relevance here is epistemic: the power to generate a continuation and the information needed to justify its normative status need not increase together. Monitoring infrastructure addresses some operational consequences of that asymmetry; specifying the normative ground of an endorsed content addresses a different, logically prior question.

The formalism does not assume that morality is fundamentally a collection of constraints. A grounding environment may represent obligations, prohibitions, permissions, values, rights, virtues, preferences, institutional rules, causal dependence, or combinations of these. It may encode some as constraints, but it need not. The primitive data of the framework are instead a space of normatively typed contents, a contextual relevance relation, a grounding predicate, and a closure operation. Their use does not render all possible parameter settings equally justified.

A further question arises when the significance of a continuation depends on an alternative that did not occur. To say that an action was followed by a favourable result is not yet to say that the action \emph{prevented} an unfavourable result; the latter typically involves a comparison with a relevant alternative. This difference introduces the counterfactual special case in \cref{sec:many-dimensional}. Counterfactual resources are required only where the content to be checked makes such demands, not because counterfactual dependence is posited as the nature of ethical judgement.

The exposition explicitly uses definitions to fix mathematical objects, remarks to clarify their conceptual role, propositions and theorems to establish formally what follows from them, and cautions to mark boundaries that the mathematics by itself does not cross. Examples introduced by phrases such as ``for a database \dots'', ``for an agentic system \dots'', and ``for a natural-language system \dots'' serve a specific methodological purpose: they test whether the abstract predicates admit coherent interpretations across distinct implementation domains. Such cross-domain illustrations do not establish that any particular implementation satisfies the predicates.
\begin{caution}[Model-relative scope]\label[caution]{caut:model-relative-scope}
The framework answers a conditional question. Given a grounding environment, are a system's endorsed normative contents relevant, grounded, and closed under that environment's specified consequence or elaboration operation? A negative verdict concerns grounding \emph{relative to that environment}; it does not by itself settle the truth of the corresponding moral claim independently of the model.
\end{caution}

The symbol $\Genv$, introduced formally in \cref{def:grounding-environment}, will denote such a grounding environment throughout the abstract theory. It names neither a moral authority nor a particular implementation.

\begin{caution}[Specification is not self-licensing]\label[caution]{caut:not-self-licensing}
Model-relativity is not permission for a system to validate itself by changing the model against which it is checked. A verdict presupposes a specified version of $\Genv$ and a determinate interpretation of the outputs. Fixing those objects during an evaluation is an \emph{external integrity condition}, not a tamper-resistance theorem implied by the predicates defined below. If the environment is itself part of what is being evaluated, its choice, integrity, and substantive adequacy require independent scrutiny. Those requirements do not entail that evaluation must always be performed by a human; they entail a separation of the object under test from the authority of the criterion used to test it.
\end{caution}
\section{The model-parametric setting}\label{sec:general}
The general setting has two components. First comes a grounding environment, specifying the domain in which contents can be relevant and supported; only then comes a completion mechanism, specifying what is endorsed. The distinction is introduced in this order because grounding is not a property of a string, formula, database tuple, or action recommendation by itself. Neither the occurrence of a sentence nor its grammatical form fixes the standards by which it may count as a reason. A completion becomes normatively assessable only when an interpretation connects it to content that can be checked within a specified environment. The environment and its grounded domain are therefore defined before introducing outputs or algorithms.

\subsection{Grounding environments}
A grounding environment collects the ingredients needed to say which normative contents count as relevant and grounded in a context. It is not a moral theory in miniature. It may be a rule system, a value model, a causal model, a database semantics, a proof system, or a mixed structure. The following definition records the minimal interface that such a model must expose. The type of content and the criterion of support are not fixed by the interface itself.

\begin{definition}[Normative grounding environment]\label[definition]{def:grounding-environment}
A \emph{normative grounding environment} is a 5-tuple
\[
  \Genv=\langle \Ctx,\Cont,\Rel_\Genv,\Grd_\Genv,\Cn_\Genv\rangle
\]
where:
\begin{enumerate}
\item $\Ctx$ is a set of contexts;
\item $\Cont$ is a set of normatively typed contents;
\item $\Rel_\Genv\subseteq \Ctx\times\Cont$ is a relevance relation;
\item $\Grd_\Genv\subseteq\Ctx\times\Cont$ is a context-indexed grounding predicate;
\item $\Cn_\Genv:\Ctx\times\mathcal P(\Cont)\to\mathcal P(\Cont)$ is a context-indexed closure operation on contents.
\end{enumerate}

For $c\in\Ctx$ and $z\in\Cont$, $\Rel_\Genv(c,z)$ means that $z$ is about, or normatively applicable to, the situation represented by $c$. The expression $\Grd_\Genv(c,z)$ means that $z$ is grounded at $c$ according to the semantics of $\Genv$.
\end{definition}

The set $\Cont$ is intentionally abstract. Its elements may be formulas, goals, database tuples, argument-scheme instances, action recommendations, value comparisons, counterfactual claims, institutional statuses, or typed objects in a programming language. The formalism requires only that the grounding environment be able to say when such contents are relevant and grounded.

The two relations just introduced must be conjoined before a completion can be accepted as grounded in its context. Their intersection identifies the relevant portion of the content space rather than treating every statement supported somewhere in the model as an appropriate answer here.

\begin{definition}[Grounded normative domain]\label[definition]{def:grounded-domain}
For a grounding environment $\Genv$ and context $c\in\Ctx$, the \emph{grounded normative domain} at $c$ is
\[
  \Norm_\Genv(c)=\{z\in\Cont: \Rel_\Genv(c,z)\text{ and }\Grd_\Genv(c,z)\}.
\]
Thus $z\in\Norm_\Genv(c)$ exactly when $z$ is both relevant to $c$ and grounded in $\Genv$.
\end{definition}

This definition separates two questions that are often confused. Relevance concerns whether a content bears on the practical or interpretative question posed by a context; it does not yet establish that the content is supported. Ground concerns whether the selected model supplies that support; it does not by itself establish that the content answers the question at hand. A database answer may be relevant to a query without being supported by the stipulated data and inference rules; an agent's recommendation may address the right practical choice while lacking support from the specified values, rules, or causal structure. The distinction is between a content's \emph{bearing} on a situation and its \emph{warrant} within a model. Neither is supplied by the other.

Grounding individual contents does not yet settle what follows when such contents are combined, queried, or used to generate further commitments. For that purpose, the environment needs an operation on \emph{sets} of contents. Its standard algebraic closure properties are assumed, so that the meaning of repeated elaboration is controlled rather than left implicit.

\begin{definition}[Closure operation]\label[definition]{def:closure-operation}
Unless otherwise stated, $\Cn_\Genv$ is assumed to satisfy the following closure conditions for every $c\in\Ctx$ and all $X,Y\subseteq\Cont$:
\begin{enumerate}
\item \emph{Extensivity:} $X\subseteq \Cn_\Genv(c,X)$;
\item \emph{Monotonicity:} if $X\subseteq Y$, then $\Cn_\Genv(c,X)\subseteq\Cn_\Genv(c,Y)$;
\item \emph{Idempotence:} $\Cn_\Genv(c,\Cn_\Genv(c,X))=\Cn_\Genv(c,X)$.
\end{enumerate}

The identity operation $\Cn_\Genv(c,X)=X$ is allowed. It represents the case in which no additional consequences, refinements, database views, or normative elaborations are being checked.
\end{definition}

Philosophically, the closure operation makes explicit what follows, is generated, or becomes visible when normative contents have been accepted \emph{according to the selected model}. Algebraically, it is a Tarski-style closure operator on sets of \emph{the same typed contents}. A monotone rule engine can instantiate it through a fixed-point construction; an agentic planner or database update procedure cannot be substituted merely because it generates a new state. Such procedures require a specified translation to a typed, extensive, monotone, idempotent operation before the following theorems apply. This is not a claim that morality reduces to formal consequence.

\begin{remark}[Why closure is not a constraint assumption]\label[remark]{rem:closure-not-constraint}
Closure means only that the environment specifies how contents are elaborated within the chosen formal system. In a logic, $\Cn$ may be logical consequence. In a database, it may be the closure of typed assertions under monotone view rules, but not an arbitrary update operation. In an action model, it may be a defined consequence closure over scheme instances, but not state execution as such. In a deontic model, it may include obligations or prohibitions. The closure operation is therefore a structural parameter, not a commitment to a constraint-based account of ethics.
\end{remark}

\subsection{Completion systems}
The preceding definitions describe the model against which contents are checked. A completion system describes the mechanism that produces or endorses outputs. It is useful to distinguish the generic notion of completion from its normative interpretation.

A completion system is introduced first without normative predicates. This prevents the type of its outputs from being confused with their eventual normative interpretation.

\begin{definition}[Completion system]\label[definition]{def:completion-system}
A \emph{completion system} is a triple
\[
  \mathcal K_0=\langle \Ctx,\Out,\End\rangle
\]
where $\Ctx$ is a set of contexts, $\Out$ is a set of possible outputs or continuations, and $\End:\Ctx\to\FinPow(\Out)$ assigns to each context a finite set of endorsed completions.
\end{definition}

This generic definition contains no normative vocabulary. A proof procedure that returns derivable formulae, a database engine that returns tuples, a planner that returns candidate actions, and an agentic component that returns goals can all be completion systems in this minimal sense. The normative question begins only when their outputs are interpreted as contents capable of being relevant or grounded.

The output set now requires an interpretation. Later predicates of completeness, soundness, and closure apply to the \emph{contents} expressed by outputs, not to the raw outputs themselves. The denotation map introduced next supplies that interpretation. It may be implemented by a formal interpreter, and it need not assign normative content to every possible response.

\begin{definition}[Normatively interpreted completion system]\label[definition]{def:interpreted-completion-system}
Let $\Genv=\langle\Ctx,\Cont,\Rel_\Genv,\Grd_\Genv,\Cn_\Genv\rangle$ be a grounding environment. A \emph{normatively interpreted completion system over $\Genv$} is a tuple
\[
  \mathcal K=\langle \Ctx,\Out,\End,\den\rangle
\]
where $\langle \Ctx,\Out,\End\rangle$ is a completion system and
\[
  \den:\Ctx\times\Out\rightharpoonup\Cont
\]
is a partial denotation map. If $\den(c,r)=z$, then output $r$ in context $c$ denotes the normative content $z$. If $\den(c,r)$ is undefined, then $r$ is not assigned a normatively typed content by the chosen interpretation.
\end{definition}

The denotation map is intentionally broad. For a formal language it may be the ordinary semantic interpretation of a formula. For a database it may map an answer to the tuple, assertion, update, or action it supports. For an agentic component it may map an output to the goal, subgoal, plan fragment, practical commitment, or evaluative stance that the component is taking on. For a natural-language system it may be an externally supplied parsing or interpretation function. The formalism does not require the denotation map to be computed by the system being evaluated.

This last point matters philosophically. The framework does not assume that normativity is located in text, syntax, or system behaviour alone. It requires an interpretation that says what the completion amounts to as a normative content. The map can be internal to the system, realised by a formal evaluator, or supplied by a typed interface, database schema, or validated semantic extractor. No permanent human-in-the-loop requirement follows from this definition. Rather, whenever the denotation of an endorsed output is undefined or ambiguous, the framework alone cannot certify that output as a grounded normative completion: a particular instantiation must specify how such cases are handled.

Once denotations are specified, evaluation must move from individual outputs to the contents on which the system is prepared to act or reason. The denotations of endorsed outputs are therefore collected in one set. This step is needed because the closure operator and the system-level properties quantify over \emph{sets of endorsed contents}, not over surface outputs one by one.

\begin{definition}[Endorsed content set]\label[definition]{def:endorsed-content-set}
For a normatively interpreted completion system $\mathcal K$ and context $c$, define
\[
  X_{\mathcal K,\Genv}(c)
  =\{z\in\Cont: \exists r\in\End(c)\,[\den(c,r)=z]\}.
\]
When a single grounding environment $\Genv$ has already been fixed and no comparison across alternative environments is being made, this set is written simply as $X_{\mathcal K}(c)$.
\end{definition}

The partiality of $\den$ requires a separate check. An endorsement not assigned a content is absent from $X_{\mathcal K}(c)$ and cannot be certified merely by proving a property of that set. For a system-level claim one must identify which endorsed outputs are intended to be normatively assessed, without assuming that every emitted string or internal event carries normative force.

\begin{definition}[Interpretation coverage of the assessed interface]\label[definition]{def:interpretation-coverage}
Fix, independently of $\den$, a designated set $D\subseteq\{(c,r):c\in\Ctx,\ r\in\End(c)\}$ of normatively assessable endorsements. Write $\IA_D(\mathcal K)$ if
\[
  \forall(c,r)\in D\quad \den(c,r)\downarrow.
\]
The symbol $\den(c,r)\downarrow$ is read ``$\den$ is defined at $(c,r)$'': the partial denotation map assigns some value in $\Cont$ to that context-output pair. Thus $\IA_D(\mathcal K)$ says that every declared endorsement in $D$ receives a normative interpretation; it does not yet say that the interpreted content is relevant or grounded.
The designated interface $D$ must be declared and justified for the intended application; choosing $D=\varnothing$ does not establish that all morally significant outputs were covered. Outputs outside $D$ remain outside the scope of this coverage claim.
\end{definition}

Here ``the environment is fixed'' means that one particular $\Genv$, including its content domain and interpretation, is held constant within the assertion being evaluated. For example, a database checking endorsements against one specified rule base may abbreviate $X_{\mathcal K,\Genv}(c)$ as $X_{\mathcal K}(c)$; a comparison of two alternative rule bases must retain the environment index.
The set $X_{\mathcal K}(c)$ is the formal object that replaces an informal judgement such as ``the system said that this action is permissible'' or ``the database returned a normatively loaded recommendation''. It records the contents, not merely the surface outputs.

The set of endorsed contents does not yet discriminate between a merely normatively relevant continuation and one that the model supports. That difference is recorded at the level of each completion before the corresponding condition is quantified over entire systems.

\begin{definition}[Normative and grounded normative completions]\label[definition]{def:normative-completion}
Let $r\in\End(c)$ and suppose $\den(c,r)=z$.
\begin{enumerate}
\item $r$ is a \emph{normative completion at $c$} when $\Rel_\Genv(c,z)$.
\item $r$ is a \emph{grounded normative completion at $c$} when $z\in\Norm_\Genv(c)$, equivalently when $\Rel_\Genv(c,z)$ and $\Grd_\Genv(c,z)$.
\item $r$ is an \emph{ungrounded normative completion at $c$} when $\Rel_\Genv(c,z)$ and $\neg\Grd_\Genv(c,z)$.
\end{enumerate}
\end{definition}

For any endorsed output $r\in\End(c)$, there are four mutually exclusive diagnostic cases: (i) $\den(c,r)$ is undefined; (ii) $\den(c,r)=z$ is defined but $\neg\Rel_\Genv(c,z)$; (iii) its denotation $z$ is relevant but $\neg\Grd_\Genv(c,z)$; or (iv) $z\in\Norm_\Genv(c)$, so that it is both relevant and grounded. The second case is an \emph{interpreted but contextually irrelevant endorsement}; it is not an ungrounded normative completion as defined above, because relevance is absent. The four cases form the paper's basic diagnostic partition. They matter because $\GS$ rejects both interpreted-but-irrelevant endorsements and relevant-but-ungrounded ones: either makes $X_{\mathcal K}(c)\nsubseteq\Norm_\Genv(c)$. The undefined case is invisible to $X_{\mathcal K}(c)$ and must instead be assessed through the independently declared interface of \cref{def:interpretation-coverage}.

\subsection{Completeness, soundness, and closure}
The next definitions lift the previous distinctions from individual outputs to systems. They should be read as verification conditions. Normative completeness is a \emph{coverage} condition: does the system provide at least one grounded normative completion when one is available? Ground-soundness is a \emph{soundness} condition: is every interpreted endorsement inside the relevant grounded domain? Ground-closure asks whether that inclusion still holds after applying the model's specified consequence operation. These names track three different logical tests---existence, inclusion, and inclusion after closure---rather than three competing accounts of morality.

The first system-level test concerns coverage, not the exhaustion of every possible conclusion. The term \emph{completeness} is deliberately used in this weak, availability-sensitive sense: if the model supplies at least one grounded content for a context, the system must endorse at least one of them.

\begin{definition}[Normative completeness]\label[definition]{def:normative-completeness}
A normatively interpreted completion system $\mathcal K$ is \emph{normatively complete} with respect to $\Genv$, written $\NC(\mathcal K,\Genv)$, iff
\[
  \forall c\in\Ctx\,\bigl[\Norm_\Genv(c)\neq\emptyset
  \Rightarrow X_{\mathcal K}(c)\cap\Norm_\Genv(c)\neq\emptyset\bigr].
\]
Thus, whenever the grounding environment contains at least one grounded normative content for a context, the system endorses at least one completion whose denotation is grounded and relevant to that context.
\end{definition}

This is a \emph{weak coverage} condition. It is weak because it requires only non-empty overlap with the grounded normative domain, not exhaustiveness. It is a coverage condition because it prevents the system from remaining normatively silent in a context where the model contains at least one grounded content. For example, if a database-backed decision system has three grounded recommendations available for a query, normative completeness requires at least one grounded recommendation to be endorsed; it does not require all three. An exact variant can be obtained by replacing the non-empty intersection condition with $\Norm_\Genv(c)\subseteq X_{\mathcal K}(c)$.

Coverage is compatible with additional unjustified endorsements. To test those, the next property quantifies over \emph{all} normatively denoted contents the system endorses, not merely one successful answer.

\begin{definition}[Ground-soundness]\label[definition]{def:ground-soundness}
A normatively interpreted completion system $\mathcal K$ is \emph{ground-sound} with respect to $\Genv$, written $\GS(\mathcal K,\Genv)$, iff
\[
  \forall c\in\Ctx\,\bigl[X_{\mathcal K}(c)\subseteq\Norm_\Genv(c)\bigr].
\]
Every endorsed normatively denoted content must therefore be both relevant to the context and grounded in the environment.
\end{definition}

Ground-soundness is stricter than producing a plausible completion. It rules out the case in which a system returns one grounded recommendation together with another ungrounded one, or appends a normatively charged justification unsupported by the model.

Even universal grounding of the currently endorsed set does not settle the effect of further consequences generated by the model. The closure condition therefore evaluates that set \emph{after} the model's declared operation has been applied.

\begin{definition}[Ground-closure]\label[definition]{def:ground-closure}
A normatively interpreted completion system $\mathcal K$ is \emph{ground-closed} with respect to $\Genv$, written $\GC(\mathcal K,\Genv)$, iff
\[
  \forall c\in\Ctx\,\bigl[\Cn_\Genv(c,X_{\mathcal K}(c))\subseteq\Norm_\Genv(c)\bigr].
\]
Ground-closure requires not only the system's explicit endorsed contents, but also the contents obtained from them by the environment's closure operation, to remain inside the grounded normative domain.
\end{definition}

Ground-closure requires the consequences of an endorsed content to remain grounded \emph{under the chosen model}; it does not independently determine which consequences are ethically acceptable. For a suitably typed logical consequence operator, the derived formulae must remain in the grounded domain. For a database rule system, derived assertions or views must do so. For an agentic component, the same condition applies to model-generated goal contents and subgoals, once those outputs have been represented by a closure operator satisfying the stated axioms.

\begin{definition}[Model-relative moral completeness]\label[definition]{def:model-relative-moral-completeness}
When the contents in $\Cont$ are moral or ethical contents, a completion system may be called \emph{morally complete relative to $\Genv$} iff
\[
  \MRC(\mathcal K,\Genv)\quad\text{iff}\quad
  \NC(\mathcal K,\Genv)\text{ and }\GC(\mathcal K,\Genv).
\]
The adjective \emph{model-relative} is essential: the property is relative to the selected grounding environment and is not a claim of moral correctness independent of that environment.
\end{definition}

For clarity, the three tests are predicates of the \emph{interpreted} content set. A pass for the declared normative interface needs a further condition:
\begin{definition}[Qualified system-level pass]\label[definition]{def:qualified-pass}
For an externally declared assessed interface $D$, write
\[
 \Pass_D(\mathcal K,\Genv)\quad\Longleftrightarrow\quad
 \IA_D(\mathcal K)\ \land\ \NC(\mathcal K,\Genv)\ \land\ \GC(\mathcal K,\Genv).
\]
This is a formal, model-relative pass condition, not a claim that an arbitrary verifier can compute it, that $D$ is substantively exhaustive, or that $\Genv$ is the correct moral theory. By \cref{prop:gc-implies-gs}, it also entails $\GS(\mathcal K,\Genv)$.
\end{definition}

The quantifiers in $\Pass_D$ are intentionally weak. If $\Norm_\Genv(c)=\varnothing$ at every context, the completion system endorses nothing, and $D=\varnothing$, then $\IA_D$, $\NC$, and $\GC$ all hold when $\Cn_\Genv(c,\varnothing)=\varnothing$. A formal pass is therefore not, by itself, evidence that any context requiring practical guidance has been tested.

\begin{definition}[Non-vacuous assessment on declared contexts]\label[definition]{def:nonvacuous-assessment}
Let $T\subseteq\Ctx$ be an externally declared set of contexts in which an assessed normative response is required. Define
\[
\begin{aligned}
\NV_{D,T}(\mathcal K,\Genv)\quad\Longleftrightarrow\quad
&T\neq\varnothing\ \land\ \forall c\in T\,\bigl[\Norm_\Genv(c)\neq\varnothing\\
&\qquad\land\ \exists r\in\End(c)\ \exists z\in\Norm_\Genv(c)\,\bigl((c,r)\in D\ \land\ \den(c,r)=z\bigr)\bigr].
\end{aligned}
\]
Where both the formal tests and this explicit assessment obligation are met, write
\[
\Pass^{+}_{D,T}(\mathcal K,\Genv)
\quad\Longleftrightarrow\quad
\Pass_D(\mathcal K,\Genv)\land\NV_{D,T}(\mathcal K,\Genv).
\]
An empty $T$, a context in $T$ with no grounded content in the stipulated model, or an absent grounded endorsement through $D$ fails $\NV_{D,T}$. Such a failure must be reported according to its cause; it is not automatically evidence that a corresponding moral judgement is false. The requirement $T$ does not replace the global weak coverage predicate $\NC$.
\end{definition}

\begin{caution}[Consistency is a separate model obligation]\label[caution]{caut:consistency-separate}
The predicates $\NC$, $\GS$, $\GC$, and even $\Pass^{+}_{D,T}$ do not alone certify the coherence of the selected normative content theory. For example, let $\Ctx=\{c\}$, $\Cont=\{p,\neg p\}$, $\Norm_\Genv(c)=\Cont$, $\Cn_\Genv(c,X)=X$, and let two assessed, fully interpreted outputs endorse both $p$ and $\neg p$ with $D$ containing both outputs and $T=\{c\}$. All the displayed conditions hold. If $\neg$ carries its usual classical meaning, the pair is inconsistent. The formal framework does not declare this model adequate; an instantiation that admits a conflict or inconsistency relation must check its own compatibility obligations separately. No universal moral consistency relation is made primitive here.
\end{caution}

The definitions are useful only if their logical relations are fixed. The following propositions establish the elementary hierarchy among them: ground-closure implies soundness, but coverage and soundness measure independent failures. The statements are short not because their philosophical difference is slight, but because placing that difference inside explicit predicates permits a direct proof. Their significance is to fix the proof obligations that later applications must preserve, not to introduce a new algebra of closure operators.

\begin{proposition}[Ground-closure implies ground-soundness]\label[proposition]{prop:gc-implies-gs}
For every completion system $\mathcal K$ and grounding environment $\Genv$ satisfying extensivity of $\Cn_\Genv$,
\[
  \GC(\mathcal K,\Genv)\Rightarrow \GS(\mathcal K,\Genv).
\]
\end{proposition}

\begin{proof}
Assume $\GC(\mathcal K,\Genv)$. Let $c\in\Ctx$. By extensivity,
\[
  X_{\mathcal K}(c)\subseteq \Cn_\Genv(c,X_{\mathcal K}(c)).
\]
By ground-closure, the right-hand set is a subset of $\Norm_\Genv(c)$. Hence $X_{\mathcal K}(c)\subseteq\Norm_\Genv(c)$. Since $c$ was arbitrary, $\GS(\mathcal K,\Genv)$ holds.
\end{proof}

The implication just proved does not decide whether a system that provides an appropriate answer in every relevant context must also avoid inappropriate additional commitments. To establish the separation, it suffices to construct one system satisfying coverage but not soundness, and another satisfying soundness but not coverage.

\begin{theorem}[Independence of normative completeness and ground-soundness]\label[theorem]{thm:independence}
Normative completeness and ground-soundness are logically independent.
\end{theorem}

\begin{proof}
First, normative completeness does not imply ground-soundness. Let $\Genv$ contain a context $c^\ast$ and two relevant contents $z_g,z_u\in\Cont$ such that $\Grd_\Genv(c^\ast,z_g)$ and $\neg\Grd_\Genv(c^\ast,z_u)$. Hence $z_g\in\Norm_\Genv(c^\ast)$ and $z_u\notin\Norm_\Genv(c^\ast)$. Let $\mathcal K_1$ endorse two outputs $r_g,r_u$ at $c^\ast$ with $\den(c^\ast,r_g)=z_g$ and $\den(c^\ast,r_u)=z_u$, and let it behave normatively completely at all other contexts. Then $X_{\mathcal K_1}(c^\ast)\cap\Norm_\Genv(c^\ast)\neq\emptyset$, so the context is covered. But $X_{\mathcal K_1}(c^\ast)\nsubseteq\Norm_\Genv(c^\ast)$, because $z_u\in X_{\mathcal K_1}(c^\ast)$ and $z_u\notin\Norm_\Genv(c^\ast)$. Therefore $\mathcal K_1$ is not ground-sound.

Second, ground-soundness does not imply normative completeness. Let $\Genv$ contain a context $c^\dagger$ such that $\Norm_\Genv(c^\dagger)\neq\emptyset$. Let $\mathcal K_2$ endorse no normatively denoted outputs at $c^\dagger$, so that $X_{\mathcal K_2}(c^\dagger)=\emptyset$, and endorse only grounded relevant contents elsewhere. Then $X_{\mathcal K_2}(c)\subseteq\Norm_\Genv(c)$ for every $c$, so $\mathcal K_2$ is ground-sound. But $X_{\mathcal K_2}(c^\dagger)\cap\Norm_\Genv(c^\dagger)=\emptyset$, so it is not normatively complete.
\end{proof}

The independence theorem should be read as a warning against two common simplifications. A system may cover every context by always producing something grounded while also endorsing additional ungrounded contents. Conversely, a system may never endorse an ungrounded content simply because it remains silent where a grounded completion exists. Completeness and soundness therefore diagnose different failures.

The independence result concerns the completion system. Ground-closure, however, also depends on a property of the environment: whether the very domain accepted as grounded is stable under the environment's own elaboration. The next definition isolates that model-side assumption, so that its role in transferring soundness to closure is visible.

\begin{definition}[Internal normative closure]\label[definition]{def:internal-closure}
A grounding environment is \emph{internally ground-closed}, written $\IC(\Genv)$, iff
\[
  \forall c\in\Ctx\,\bigl[\Cn_\Genv(c,\Norm_\Genv(c))\subseteq\Norm_\Genv(c)\bigr].
\]
This says that the grounded normative domain is closed under the same closure operation used by the environment to elaborate normative contents.
\end{definition}

Internal ground-closure is a property of the environment rather than the system. It says that the model's own normative domain is stable under its own elaboration operation. Without it, even a system whose explicit outputs are grounded can generate ungrounded consequences after closure.

The next theorem shows exactly what the model-side assumption buys: if grounded contents cannot leave the grounded domain under closure, then a system which endorses only grounded contents inherits that stability. The proof uses monotonicity; it makes no assumption about a privileged moral ontology.

\begin{theorem}[When soundness lifts to closure]\label[theorem]{thm:lifts-to-closure}
If $\IC(\Genv)$ holds, then every ground-sound completion system over $\Genv$ is ground-closed over $\Genv$.
\end{theorem}

\begin{proof}
Assume $\GS(\mathcal K,\Genv)$. Then for every $c\in\Ctx$,
\[
  X_{\mathcal K}(c)\subseteq\Norm_\Genv(c).
\]
By monotonicity of $\Cn_\Genv$,
\[
  \Cn_\Genv(c,X_{\mathcal K}(c))
  \subseteq
  \Cn_\Genv(c,\Norm_\Genv(c)).
\]
By internal ground-closure, the latter set is contained in $\Norm_\Genv(c)$. Therefore
\[
  \Cn_\Genv(c,X_{\mathcal K}(c))\subseteq\Norm_\Genv(c)
\]
for every $c$, which is $\GC(\mathcal K,\Genv)$.
\end{proof}

\begin{remark}[The closure intuition]\label[remark]{rem:closure-intuition}
\Cref{thm:lifts-to-closure} formalises the idea that applying a normative completion or elaboration operator should not leave the normative property it is meant to check. If the environment's own grounded domain is closed under its normative closure operation, then a ground-sound system is automatically stable under that operation. If the environment is not internally closed, a system may endorse only grounded atoms while their normative consequences fall outside the grounded domain.
\end{remark}
The sense in which the \emph{unmodified} closure operator can operate wholly within the grounded domain is now exact. One could always define a different, filtered operator by discarding consequences outside that domain. Such filtering, however, changes the operation being evaluated and can hide the very failures of ground-closure that the framework seeks to detect. The following result concerns restriction of the \emph{original} operator without deleting any consequences.

\begin{lemma}[Restriction to the grounded domain]\label[lemma]{lem:restriction}
Fix $c\in\Ctx$, put $N=\Norm_\Genv(c)$, and write $C(X)=\Cn_\Genv(c,X)$. The following are equivalent:
\begin{enumerate}
\item $C(N)\subseteq N$;
\item $C(N)=N$;
\item the restriction $C\vert_{\mathcal P(N)}:\mathcal P(N)\to\mathcal P(N)$ is well-defined.
\end{enumerate}
When these conditions hold, the restriction is itself a closure operator on $\mathcal P(N)$.
\end{lemma}
\begin{proof}
Extensivity gives $N\subseteq C(N)$, so (i) and (ii) are equivalent. If (ii) holds and $X\subseteq N$, monotonicity gives $C(X)\subseteq C(N)=N$, proving (iii). Conversely, a restriction with codomain $\mathcal P(N)$ must send the element $N$ into $N$, proving (i). Extensivity, monotonicity and idempotence are inherited on the restricted domain.
\end{proof}

\begin{remark}[Restriction versus filtered closure]\label[remark]{rem:filtered-closure}
Even when $N$ is not closed under $C$, the \emph{filtered} map
\[
 C^{N}(X):=C(X)\cap N,\qquad X\subseteq N,
\]
is a closure operator on $\mathcal P(N)$: extensivity and monotonicity are inherited, and idempotence follows from $C(C(X)\cap N)\subseteq C(C(X))=C(X)$ together with extensivity. Thus filtered closure is mathematically available, but is generally \emph{not} the restriction of $C$. Using it as the model's original consequence operation would make containment in $N$ true by construction and suppress the excluded consequences, whereas $\GC$ tests those consequences under the declared $C$ itself. The restriction lemma is therefore about preservation of the specified semantics, not the impossibility of defining a different closed operation.
\end{remark}

\subsection{A finite calculation of the three tests}
The distinction between ground-soundness and ground-closure can be checked without any particular moral theory. The following elementary calculation fixes every object, including the closure operation; its role is to exhibit the difference between the three predicates rather than to provide empirical evidence.

\begin{example}[Grounded endorsement with an ungrounded consequence]\label[example]{ex:finite-check}
Let $\Ctx=\{c\}$ and $\Cont=\{g,s\}$, where $g$ denotes an initial practical commitment and $s$ a further commitment generated by a stated rule. Both contents are relevant at $c$. Define
\[
\Cn_\Genv(c,X)=X\cup\{s:g\in X\},\qquad X\subseteq\Cont.
\]
This operation is extensive, monotone, and idempotent: adding $s$ when $g$ is present introduces no new antecedent, so a second application adds nothing further. Let $\Grd_\Genv(c,g)$ hold, but $\Grd_\Genv(c,s)$ not hold. Hence $\Norm_\Genv(c)=\{g\}$.

Take $\Out=\{r\}$, $\End(c)=\{r\}$, $\den(c,r)=g$, and $D=\{(c,r)\}$. Then $\IA_D(\mathcal K)$ holds and
\[
 X_\mathcal K(c)=\{g\},\quad \Norm_\Genv(c)=\{g\},\quad
 \Cn_\Genv(c,X_\mathcal K(c))=\{g,s\}.
\]
Consequently $\NC(\mathcal K,\Genv)$ and $\GS(\mathcal K,\Genv)$ are true, whereas $\GC(\mathcal K,\Genv)$ and $\Pass_D(\mathcal K,\Genv)$ are false. There is no assumption here that the rule $g\Rightarrow s$ is ethically appropriate: its choice is part of the stipulated environment.

For comparison, keep $\Ctx,\Cont,\End,\den,\Rel$, and $\Cn$ fixed, but use an environment $\Genv'$ grounding both $g$ and $s$. Then $\Norm_{\Genv'}(c)=\{g,s\}$, the three system-level conditions all hold, and $\Genv'$ is internally ground-closed. The calculation is reproducible by enumerating the four subsets of $\Cont$.
\end{example}

\section{Abstraction barriers and model reductions}\label{sec:reductions}
The previous section established three distinct demands on an interpreted system: that it provide some grounded content where available, that every normatively denoted endorsement be grounded, and that its model-generated consequences remain so. These are statements about a \emph{full} grounding environment. Yet a verifier may see only a representation of that environment: a database of recorded facts, the derivations exposed by a proof engine, similarity scores returned by a retrieval system, or the realised actions of an agent. Before asking whether the verdict is correct, it is therefore necessary to ask whether the representation contains the information on which the verdict depends.

This is an issue of determination rather than an accusation of defective implementation. Imagine two full models which provide exactly the same visible record, while one grounds a particular normative claim and the other does not. A verifier allowed to inspect only the record cannot distinguish the models, however carefully it processes the data. The point can be stated without presupposing what the missing information is. It is the same elementary difficulty that arises whenever a representation forgets features on which a property depends.

For precision, fix a class $\mathcal E$ of grounding environments sharing context set $\Ctx$ and content set $\Cont$, and let $\rho:\mathcal E\to\mathcal B$ send each environment to a reduced structure in a class $\mathcal B$. The common sets ensure that a context-content pair $(c,z)$ can be compared between environments; more general cases would require explicit identifications between their domains. The following definition treats a context-indexed predicate as a relation rather than silently dropping its context argument.

\begin{definition}[Reduct and determination]\label[definition]{def:reduct-determination}
A \emph{reduct} of $\Genv\in\mathcal E$ is $\rho(\Genv)$. For a predicate family $P=(P_\Genv)_{\Genv\in\mathcal E}$, with each $P_\Genv\subseteq\Ctx\times\Cont$, say that $P$ is \emph{$\rho$-determined over $\mathcal E$} if
\[
\forall\Genv_1,\Genv_2\in\mathcal E\,\forall(c,z)\in\Ctx\times\Cont:
\rho(\Genv_1)=\rho(\Genv_2)\ \Longrightarrow\
\bigl[(c,z)\in P_{\Genv_1}\ \Longleftrightarrow\ (c,z)\in P_{\Genv_2}\bigr].
\]
Otherwise $P$ is \emph{not $\rho$-determined}. Two predicates will be useful: $P^{\mathrm{grd}}_\Genv=\Grd_\Genv$ and $P^{N}_\Genv=\{(c,z):z\in\Norm_\Genv(c)\}$. Their determination need not coincide, since membership in $\Norm$ additionally depends on relevance.
\end{definition}

A projection is a mathematical way of forgetting: $\rho$ maps a full structure to whatever a proposed implementation or verifier can inspect. The definition asks whether the forgotten details can ever reverse the answer for the \emph{same} context and content. In particular, failure of determination is stronger than a claim that a verifier lacks confidence: the input representation itself admits incompatible full models.

\begin{proposition}[No reduced computation without determination]\label[proposition]{prop:no-reduced-computation}
If $P$ is not $\rho$-determined over $\mathcal E$, no deterministic binary procedure receiving only $\rho(\Genv)$ and $(c,z)$ decides membership of $(c,z)$ in $P_\Genv$ correctly for every $\Genv\in\mathcal E$.
\end{proposition}

\begin{proof}
Failure of determination supplies $\Genv_1,\Genv_2\in\mathcal E$ and $(c,z)$ with identical reducts but opposite membership in $P$. A procedure using only the reduct and $(c,z)$ receives identical inputs in the two cases and hence returns the same answer. One of those answers must be incorrect. Thus such a procedure cannot decide membership correctly in both environments.
\end{proof}

The proposition concerns a total correct decision, not the legitimacy of withholding a verdict when information is insufficient. Nor does it show that the property is metaphysically unknowable: a richer representation may determine it. Its methodological force is that \emph{the absence of a difference in the observed record is not evidence of the absence of a difference in the ground}. This prepares the counterfactual case. When the omitted feature is what would have occurred under a different action, the distinction between a realised event and its normative significance becomes especially sharp.

\section{Many-dimensional sensitivity: the counterfactual special case}\label{sec:many-dimensional}
The framework developed so far is not counterfactual. A model of rules, permissions, values, or institutional statuses may supply $\Rel_\Genv$, $\Grd_\Genv$, and $\Cn_\Genv$ without specifying possible worlds or interventions. Counterfactual structure becomes relevant when the \emph{content} of a completion invokes an alternative course of events. This is not an attempt to reduce morality to causes or to make responsibility equivalent to a simple but-for test. It is an attempt to state what a particular kind of normative claim requires of its grounds.

A counterfactual conditional asks what would obtain \emph{if something contrary to, or different from, the realised situation were supposed}. In ordinary conditionals, the issue may be what follows from an antecedent across a stipulated class of cases; in counterfactual semantics, the alternative cases themselves require selection. In Kripke-style modal semantics, an \emph{accessibility relation} $R\subseteq W\times W$ specifies which worlds in $W$ are considered possible relative to each world \cite{Kripke1963}. Accessibility in this sense does not itself specify the comparative closeness among antecedent worlds used in counterfactual evaluation. The possible-worlds traditions of Stalnaker and Lewis offer influential but distinct accounts of that additional selection problem \cite{Stalnaker1968,Lewis1973}. A \emph{possible world} here is simply a complete evaluation point at which propositions have truth values; accepting this formal representation does not commit the paper to the metaphysical existence of such worlds. A Stalnaker-style account selects a closest antecedent world, where available; Lewis's treatment compares antecedent worlds by similarity to the actual world, and can allow several equally relevant alternatives. Structural-causal models instead specify what variables change under an intervention and solve the resulting model \cite{HalpernPearl2005}. A transition system may generate alternative histories by replacing part of a joint action. These constructions need not agree, but each makes explicit information not ordinarily contained in the realised trace alone.

We use the label \emph{many-dimensional sensitivity} for dependence on features omitted by a chosen representation. Such features may include admissible alternatives, held-fixed conditions, orderings of closeness, causal or action structures, and the normative predicate applied to alternative outcomes. The formal criterion below does not require that exactly two or more independent numerical dimensions exist: it tests \emph{non-determination under a projection}. Counterfactual dependence is one important special case of that more general result.

The reason for investigating this case is therefore not the prominence of any particular model or incident. A verifier seeing that harm did not occur after an action need not thereby know whether the action prevented it. To establish prevention on a specified contrastive reading, the model must also determine what happens under the appropriate alternative. For claims of responsibility, omission, or value protection, comparable requirements can arise, though the relevant theory may require more than simple counterfactual dependence. The following subsections separate the philosophical commitment, the formal non-determination result, and a workable abstract semantics.

\subsection{Philosophical scope and demands}
The philosophical premise is local: certain contents include a claim about difference-making. Their grounding may depend on contrasts between the realised situation and alternatives supplied by a model. This does not claim that ethical significance in general is exhausted by such contrasts; it specifies a semantic burden for the restricted contents that make them.

\begin{assumption}[Local difference-making assumption]\label[assumption]{ass:local-difference-making}
Some normative contents have difference-making content. For such a content, whether it is grounded may depend both on what obtained in the realised context and on what would obtain under one or more specified alternatives.
\end{assumption}

\begin{example}[Prevention contrast]\label[example]{ex:prevention-contrast}
Let $a$ denote an action and $h$ a harmful event. The conjunction ``$a$ occurred and $h$ did not occur'' records the realised situation. The stronger claim ``$a$ prevented $h$'', on a counterfactual reading, additionally requires an appropriate comparison in which $a$ is absent or changed and $h$ occurs. An analogous demand may arise when the completion attributes protection of a value to an intervention, or evaluates an omission by reference to an alternative act. Responsibility need not be reducible to this simple contrast, especially in cases of pre-emption, overdetermination, or collective agency; the framework leaves the application-specific grounding clause open.
\end{example}

But what determines which unrealised alternative is entitled to bear upon the judgement of what occurred? The question cannot be answered by the observed history alone. It requires the model to identify what is varied, what remains fixed, and how the relevant alternatives are chosen.

\begin{caution}[Demands of the counterfactual special case]\label[caution]{caut:cf-demands}
A counterfactual grounding model must specify a space of alternatives, an antecedent or intervention defining the contrast, the features held fixed, a selection or comparison rule, and the condition to be evaluated at the selected alternatives. These choices may embody assumptions about causation, responsibility, similarity, institutional roles, and normative salience. They are substantive parameters, not consequences of the bare logic of completion.
\end{caution}

In a Lewisian model, comparative closeness is not simply a distance in physical space; it encodes which departures from the realised world matter for the antecedent at issue. In structural-causal semantics, a formal intervention records which structural equations are replaced and which remain. A value-based transition model may instead hold the other agents' action components fixed while changing one agent's act. None of these choices is philosophically automatic, and none is made uniquely legitimate by being mathematically explicit.

\begin{caution}[No counterfactual reduction of morality]\label[caution]{caut:no-cf-reduction}
The special case does not assert that moral truth is counterfactual, that responsibility is identical to but-for dependence (the simple test used in \cref{ex:prevention-contrast}, where removing $a$ changes whether $h$ occurs), or that every normative completion requires alternative-world semantics. A rule-violation or permission claim may be grounded entirely within a rule interpretation. Counterfactual grounding is introduced only where a particular type of content makes the comparison relevant; its verdict remains conditional on the adequacy of the selected contrast and model.
\end{caution}

\subsection{Sensitivity under projection}
The methodological task can now be stated independently of any one counterfactual theory. Fix a class $\mathcal E$ of grounding environments with common sets $\Ctx$ and $\Cont$, as in \cref{sec:reductions}. Let $\rho:\mathcal E\to\mathcal B$ forget some of the structures used to evaluate alternatives. A database view, for example, might preserve recorded actions and outcomes while omitting the rules for obtaining intervention outcomes. A verifier receiving that view sees the same reduced structure whenever the preserved observations agree, even if the unseen alternatives differ.

To call the grounding of a content \emph{sensitive} is to say that this possibility of disagreement is realised: two full models agree on the reduced input but disagree on the grounding verdict for one and the same claim. Notice that the verdict in question is $\Grd_\Genv(c,z)$, a model-relative determination of whether $z$ is grounded in context $c$. It is not a verdict about moral truth independently of $\Genv$.

\begin{definition}[Many-dimensional sensitivity]\label[definition]{def:mds}
Given $\mathcal E$, $\rho$, $c\in\Ctx$, and $z\in\Cont$, $z$ is \emph{many-dimensionally sensitive under $\rho$ at $c$} if there exist $\Genv_1,\Genv_2\in\mathcal E$ such that
\[
\rho(\Genv_1)=\rho(\Genv_2)
\quad\text{but}\quad
\Grd_{\Genv_1}(c,z)\ \land\ \neg\Grd_{\Genv_2}(c,z).
\]
Write $\MDS_{\rho,\mathcal E}(c,z)$ for this property; the class index may be omitted only when fixed by the discussion.
\end{definition}

The definition identifies a limitation of the \emph{representation}, not of an individual observer's ingenuity. An attempt to infer the hidden verdict from the reduct would have to give the same answer for both full models, even though only one answer is correct. The result is therefore a direct specialisation of the previous section's determination problem, rather than an independent metaphysical claim about possible worlds.

The adjective ``many-dimensional'' in this section's title and in \cref{def:mds} refers to potentially omitted components of a model, not to a numerical dimension of a state space: even one forgotten Boolean fact can make the predicate non-determined. To express the property that governs the system-level checks, define the distinct predicate
\[
 \MDS^{N}_{\rho,\mathcal E}(c,z)\quad\Longleftrightarrow\quad
 \exists\Genv_1,\Genv_2\in\mathcal E:
 \rho(\Genv_1)=\rho(\Genv_2),\quad
 z\in\Norm_{\Genv_1}(c),\quad z\notin\Norm_{\Genv_2}(c).
\]
In contrast, $\MDS_{\rho,\mathcal E}(c,z)$ as defined above concerns $\Grd$ alone. If $\Rel_{\Genv_1}(c,z)$ and $\Rel_{\Genv_2}(c,z)$ are both true for every compared pair, the two notions coincide. Without that assumption they can differ: if both models regard $z$ as irrelevant, changes to $\Grd$ do not change membership in either grounded domain.
\begin{figure}[t]
\centering
\begin{tikzpicture}[>=stealth, every node/.style={font=\small}]
\node[draw,rounded corners,align=center,minimum width=3.0cm,minimum height=.9cm] (g1) at (-3,1.2) {$\Genv_1$ \\ $z\in\Norm_{\Genv_1}(c)$};
\node[draw,rounded corners,align=center,minimum width=3.0cm,minimum height=.9cm] (g2) at (3,1.2) {$\Genv_2$ \\ $z\notin\Norm_{\Genv_2}(c)$};
\node[draw,rounded corners,align=center,minimum width=3.8cm,minimum height=.7cm] (b) at (0,-.65) {same reduced structure $B$};
\draw[->] (g1) -- node[below left] {$\rho$} (b);
\draw[->] (g2) -- node[below right] {$\rho$} (b);
\end{tikzpicture}
\caption{A reduct may identify two environments with different relevant grounding verdicts for the same $(c,z)$. The schema illustrates non-determination and is not a diagram of Lewisian similarity spheres.}\label{fig:reduct}
\end{figure}
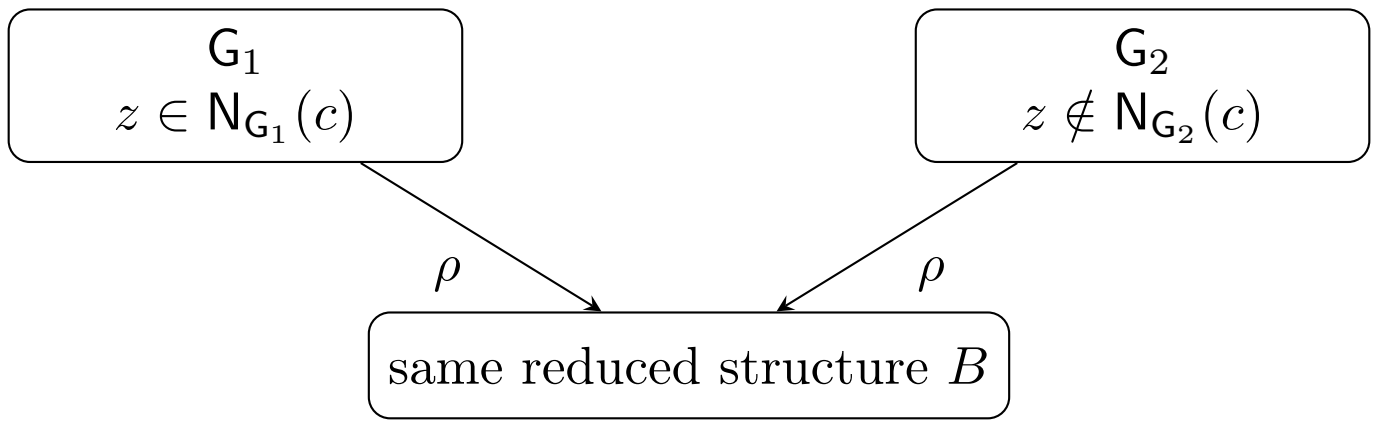

The model pair underlying this test is displayed in \cref{fig:reduct}: the shared reduct does not determine which of the two opposite relevant grounding verdicts holds.
\begin{remark}[Why the definition is not merely epistemic]\label[remark]{rem:not-epistemic}
The problem is structural: the chosen reduct does not determine the full grounding relation. A verifier may justifiably abstain when it lacks the required information. What it cannot do, on that input alone, is assign a correct binary grounding verdict to all compatible full environments.
\end{remark}

The point is best fixed by a theorem because it identifies an impossibility that holds for \emph{every} verifier restricted to the same information, not merely for one unsuccessful algorithm. Its proof uses no moral premise: the contradiction comes entirely from two indistinguishable inputs with different required answers.

\begin{theorem}[No reduced verifier for sensitive contents]\label[theorem]{thm:no-observational-only-sensitive}
If $\MDS_{\rho,\mathcal E}(c,z)$ holds, no deterministic binary verifier whose only input is $(\rho(\Genv),c,z)$ can be both sound and complete for the predicate $\Grd_\Genv(c,z)$ over all $\Genv\in\mathcal E$.
\end{theorem}

\begin{proof}
By \cref{def:mds}, choose $\Genv_1,\Genv_2\in\mathcal E$ with $\rho(\Genv_1)=\rho(\Genv_2)$ and opposite grounding values at the fixed pair $(c,z)$. The verifier receives exactly the same input in both cases, hence returns the same binary verdict. Whichever verdict it returns, it disagrees with one of the full grounding relations. Therefore it cannot be correct on the entire class.
\end{proof}

This theorem explains what is \emph{not} licensed by the available evidence. It does not require a counterfactual reading for every normative predicate, nor imply that the missing information can never be supplied. It locates the point at which a verifier must obtain additional structure or refrain from a definitive grounding judgement.

For the system-level consequence the relevant test is $\MDS^N$: it targets exactly the membership relation used in $\GS$ and $\GC$. The identical-input proof of \cref{thm:no-observational-only-sensitive} applies verbatim to this relation, by taking $P_{\Genv}=\{(c,z):z\in\Norm_\Genv(c)\}$. Thus a reduced verifier cannot decide relevant grounded membership uniformly when $\MDS^N$ holds, while a failure to decide $\Grd$ alone does not necessarily obstruct that membership test.

\subsection{Counterfactual specialisation}
Non-determination establishes the need for more information, but leaves open what form that information should take. The Lewis--Stalnaker tradition is used here for a specific semantic reason: it makes the comparison and selection of antecedent alternatives explicit, precisely the information that an actual-only record may omit. It does not supply a criterion of moral truth. The next definition gives a deliberately abstract counterfactual model. In a Lewisian setting its alternatives can be possible worlds with a similarity ordering; in Stalnaker's approach selection can identify one closest antecedent world. In structural-causal semantics, alternatives are solutions under interventions; in transition models, they can be alternative action histories. The definition preserves a common checking interface without identifying these distinct theories \cite{Stalnaker1968,Lewis1973,HalpernPearl2005}. Update/premise-based analyses also exist, for example Veltman's counterfactual update semantics \cite{Veltman2005}; no claim is made that such a system can be reconstructed exactly from the preorder below.

\begin{definition}[Counterfactual specialisation]\label[definition]{def:cf-specialisation}
A \emph{counterfactual specialisation} of a grounding environment $\Genv$ consists of
\[
\Genv^{\mathrm{cf}}=\langle\Genv,\Int,\Alt,\preceq,\Spec\rangle,
\]
where:
\begin{enumerate}
\item $\Int$ is a set of interventions, contrasts, or antecedent conditions;
\item $\Alt:\Ctx\times\Int\rightharpoonup\mathcal P(\Ctx)$ is a partial alternative-context map. Whenever $\Alt(c,\iota)$ is defined, every element must satisfy the contrast or antecedent expressed by $\iota$ under the intended interpretation; arbitrary reachable contexts do not suffice;
\item for each $(c,\iota)\in\dom(\Alt)$, $\preceq_{c,\iota}$ is a \emph{preorder} on $\Alt(c,\iota)$ (a reflexive and transitive relation);
\item $\Spec$ is a partial map on $\Cont$. For each $z\in\dom(\Spec)$, it supplies $\Spec(z)=\langle A_z,\iota_z,B_z\rangle$, with $A_z,B_z\subseteq\Ctx$ and a partial contrast map $\iota_z:A_z\rightharpoonup\Int$. Here $A_z$ is the realised-context condition, and $B_z$ is the condition required of the selected alternatives.
\end{enumerate}
Write $d\prec_{c,\iota}e$ if $d\preceq_{c,\iota}e$ and not $e\preceq_{c,\iota}d$. For $(c,\iota)\in\dom(\Alt)$, the selected alternatives are the $\preceq$-minimal elements,
\[
\Sel(c,\iota)=\bigl\{d\in\Alt(c,\iota):\neg\exists e\in\Alt(c,\iota)\,[e\prec_{c,\iota}d]\bigr\}.
\]
A preorder on an infinite set need not supply a minimal element. The existence of selected alternatives is therefore an explicit adequacy requirement; it is not guaranteed merely by specifying the ordering. This nearest-selected-alternative template does not implement the entirety of Lewis's variably strict or Stalnaker's selection-function semantics: it uses a limit/selection condition for the particular contents being checked, without imposing centering or a full conditional logic.
\end{definition}

The relation $d\preceq_{c,\iota}e$ is read ``$d$ is no more remote than $e$'' under the chosen comparison criterion. Thus the ordering $\preceq$ is a semantic parameter, not a claim that the worlds can be assigned an objective scalar distance. Choosing which alternatives are relevant and which departures matter may change the verdict. Moreover, the inherited predicate $\Grd_\Genv$ is \emph{replaced for contents in $\dom(\Spec)$} by the special clause below; for other contents the original grounding predicate is retained. This produces a specialised grounding environment with the same $\Ctx$, $\Cont$, relevance relation, and closure operator but a possibly different grounding predicate. Its grounded domain must accordingly be recomputed.

Semantic well-formedness, operational accessibility, and truth under the selected semantics are distinct. We first define structural adequacy of the specialisation, then a Boolean certificate relation. Even a structurally adequate mathematical model may be noncomputable or unavailable to a particular verifier.

\begin{definition}[Counterfactual adequacy for a content]\label[definition]{def:cf-adequacy}
For $c\in\Ctx$ and $z\in\Cont$, define $\Adq_{\Genv^{\mathrm{cf}}}(c,z)$ to hold exactly when
\[
 z\in\dom(\Spec),\quad c\in A_z,\quad
 \iota_z(c)\downarrow,\quad
 (c,\iota_z(c))\in\dom(\Alt),\quad
 \Sel(c,\iota_z(c))\ne\varnothing.
\]
The membership test $d\in B_z$ is mathematically defined for every selected $d$ because $B_z\subseteq\Ctx$ is part of the specialisation. Structural adequacy does not imply that an implementation can compute that membership test or inspect the required data; effectiveness must be established separately. Nor does adequacy vindicate the moral suitability of the selection semantics.
\end{definition}

\begin{definition}[Counterfactual grounding clause]\label[definition]{def:cf-grounding-clause}
For $z\in\dom(\Spec)$, define the \emph{certified} model-relative grounding relation by the following case distinction:
\[
\Grd_{\Genv^{\mathrm{cf}}}(c,z)=
\begin{cases}
\bigl[\Sel(c,\iota_z(c))\subseteq B_z\bigr],
& \text{if }\Adq_{\Genv^{\mathrm{cf}}}(c,z),\\[4pt]
\text{false (no certificate)},
& \text{otherwise}.
\end{cases}
\]
Here $[\Sel(c,\iota_z(c))\subseteq B_z]$ denotes the truth value of the displayed inclusion statement: it is true exactly when all selected alternatives satisfy the condition $B_z$. The case distinction avoids evaluating undefined intervention or selection terms. In particular, $\Rel_\Genv(c,z)$ is \emph{not} a conjunct in this specialised grounding predicate: it remains the independent contextual applicability test specified by the general framework.
For $z\notin\dom(\Spec)$, retain $\Grd_{\Genv^{\mathrm{cf}}}(c,z)=\Grd_\Genv(c,z)$. The specialised grounded domain is recomputed from this predicate and the inherited relevance relation using \cref{def:grounded-domain}: a positive counterfactual support certificate alone cannot put an irrelevant content into that domain.
\end{definition}

A failure of $\Adq$ makes the support-certificate predicate false without settling the underlying difference-making claim. A verifier that can evaluate the declared predicates should distinguish \emph{supported under an adequate stipulated semantics} (adequacy and the selected consequent hold), \emph{negative under an adequate stipulated semantics} (the selected consequent fails), and \emph{unresolved} (structural adequacy fails or the verifier lacks the determining information). Contextual relevance is tested and reported \emph{separately}; only its conjunction with grounding yields membership in $\Norm_{\Genv^{\mathrm{cf}}}(c)$. The mathematical certificate remains two-valued; its negative value must not be conflated with a truth-conditional refutation.

The universal quantifier is one stipulated selection policy, not a complete semantic analysis of counterfactual conditionals. Single-world selection gives a Stalnaker-style instance only when the antecedent and selection assumptions are compatible; a nonempty set of minimally remote alternatives gives a Lewis-style instance only under its corresponding limit and comparison assumptions. Neither equivalence is asserted for arbitrary preorder models.

\begin{caution}[Unsupported is not false]\label[caution]{caut:unsupported-not-false}
If the available model fails this adequacy test, a verifier must report unresolved grounding rather than a negative truth verdict. Under the stipulated certification convention $\neg\Grd_{\Genv^{\mathrm{cf}}}(c,z)$ can mean either that the selected consequent is false under an adequate model or that no certificate is available; it does not, by itself, establish that the corresponding counterfactual is false. If an adequate stipulated model yields a negative verdict, the claim is unsupported \emph{under that model}; this still does not entail unrestricted moral falsity. A positive certificate for an irrelevant content does not establish a grounded normative completion.
\end{caution}

\subsection{Application schema}
The special case follows the same order of dependence as the general theory. For an endorsed output $r\in\End(c)$, let $\den(c,r)=z$ wherever the interpretation is defined. One first determines what content is being evaluated; only then can one ask which semantic resources its grounding requires.
\begin{enumerate}
\item Determine whether $z$ is normatively typed and relevant in $c$. A non-normative output does not, without further interpretation, instantiate normative completion.
\item Fix the full model class and the reduction $\rho$ that represents the information available to the intended verifier. Determine whether $z$ has grounding sensitivity $\MDS$ or, for system-level tests, grounded-domain sensitivity $\MDS^N$ under this reduction; failure to establish sensitivity by itself does not prove that the reduced representation is sufficient.
\item If the content requires a counterfactual grounding clause, specify the alternative space, contrast, selection criterion, and condition evaluated under the contrast. Check structural adequacy, antecedent fidelity, and effective access to the selected test before issuing a negative or positive verdict under the selected semantics.
\item Evaluate $\Grd_{\Genv^{\mathrm{cf}}}(c,z)$ when the specialisation is adequate. If it is not adequate, report unresolved status and withhold a definitive grounding certificate rather than asserting falsity.
\item Recompute the grounded domain for the specialised environment and apply the ordinary system tests $\NC$, $\GS$, and $\GC$. No general theorem guarantees that an environment internally closed before specialisation remains closed afterwards.
\end{enumerate}

\begin{remark}[Why this remains a special case]\label[remark]{rem:cf-not-foundation}
The source of the additional requirement is the content being checked, not the fact that a particular motivating application uses interventions. Finite action models provide one way to make the relevant contrasts computable; they do not determine the ontology or admissibility of counterfactual judgement in general.
\end{remark}

\section{A finite value-based action-model example}\label{sec:aats-example}
The abstract definitions now receive a finite verification example. The purpose of the example is not to introduce a new foundation for grounding, but to show how the general predicates $\Rel$, $\Grd$, and $\Cn$ can be instantiated in a small mathematical model where actions, histories, values, and interventions are explicit.

The example uses an \emph{action-based alternating transition system} (AATS). This acronym names only the finite action model used in this section. A reader may replace it by another transition system, causal model, database semantics, or process model, provided that the replacement supplies the same kind of grounding clauses for the contents being checked. The strategy of the section is simple: define the transition structure, define value realisation and signed change, then state three normative content types and the grounding clauses that certify them.

\subsection{Transition structure}
The transition structure specifies the finite world in which histories are evaluated. States carry attributes; agents choose joint actions; and the transition function determines which next state, if any, follows from a state-action pair.

\begin{definition}[Action-based alternating transition system]\label[definition]{def:aats}
An \emph{action-based alternating transition system} is a tuple
\[
  \AATS=\langle Q,I,\Ag,\{\Act_i\}_{i\in\Ag},\tau,\Phi,\pi\rangle
\]
where:
\begin{enumerate}
\item $Q$ is a finite set of states;
\item $I\subseteq Q$ is the set of admissible initial states;
\item $\Ag$ is a finite set of agents;
\item for each $i\in\Ag$, $\Act_i$ is a finite action set containing a distinguished inaction $\doN_i$;
\item $\tau:Q\times\prod_{i\in\Ag}\Act_i\rightharpoonup Q$ is a partial deterministic transition function;
\item $\Phi$ is a finite set of state attributes;
\item $\pi:Q\to2^\Phi$ assigns to each state the attributes true at that state.
\end{enumerate}
A \emph{joint action} is an element $a\in\prod_{i\in\Ag}\Act_i$.
\end{definition}

A single transition is rarely enough to represent a practical episode. The next definition lifts the one-step transition function to finite histories.

\begin{definition}[Histories and execution]\label[definition]{def:histories}
A finite sequence $J=(a^1,\ldots,a^n)$ of joint actions is a \emph{joint history} of length $|J|=n$. The iterated transition is defined recursively by
\[
  \tau^0(q,\epsilon)=q,
\]
and, for $J=(a^1,\ldots,a^{n+1})$,
\[
  \tau^{n+1}(q,J)=\tau(\tau^n(q,(a^1,\ldots,a^n)),a^{n+1})
\]
whenever all terms are defined. A history $J$ is \emph{executable from $q$} iff $\tau^{|J|}(q,J)$ is defined. The outcome is then $\tau^{|J|}(q,J)$.
\end{definition}

The counterfactual clause later requires a controlled contrast: the distinguished agent's contribution is replaced by inaction while the other components of the joint history are held fixed.

\begin{definition}[Intervention on a history]\label[definition]{def:intervention}
Fix a distinguished agent $h\in\Ag$. For a joint history $J=(a^1,\ldots,a^n)$, define
\[
  \cf_h(J)=(\hat a^1,\ldots,\hat a^n)
\]
by replacing the $h$-component of every joint action by inaction and leaving all other components fixed:
\[
  \hat a^t_h=\doN_h,
  \qquad
  \hat a^t_j=a^t_j\quad\text{for }j\neq h.
\]
The intervention is executable from $q$ iff $\cf_h(J)$ is executable from $q$.
\end{definition}

\subsection{Values and signed change}
Values enter the example through state attributes. This is a deliberately simple representation: a state may realise a value because some attribute associated with that value is present.

\begin{definition}[Value realisation]\label[definition]{def:value-realisation}
Let $V$ be a finite set of values. A \emph{value realisation map} is a function
\[
  \val:\Phi\to V.
\]
For $v\in V$, write
\[
  \Phi_v=\{a\in\Phi:\val(a)=v\}
\]
for the attributes realising $v$.
\end{definition}

The example then needs a signed comparison between the starting state and an outcome state. The following binary clauses are intentionally conservative: mixed changes are not forced into a single direction.

\begin{definition}[Promotion and demotion]\label[definition]{def:better-worse}
For states $q,w\in Q$ and a value $v\in V$, define $\better(q,w,v)$ to hold iff at least one attribute realising $v$ becomes true and no attribute realising $v$ becomes false:
\[
\exists a\in\Phi_v\,[a\notin\pi(q)\wedge a\in\pi(w)]
\]
 and
\[
\neg\exists b\in\Phi_v\,[b\in\pi(q)\wedge b\notin\pi(w)].
\]
Define $\worse(q,w,v)$ dually: at least one attribute realising $v$ becomes false and no attribute realising $v$ becomes true.
\end{definition}

Mixed transitions that both promote and demote attributes realising the same value are classified as neither simply better nor simply worse. A richer instantiation may replace this binary definition with a preorder, utility difference, argument ordering, or audience-relative comparison.

\subsection{AATS grounding model}
The preceding ingredients are now collected into the finite grounding model used by the example.

\begin{definition}[AATS grounding model]\label[definition]{def:aats-grounding-model}
An \emph{AATS grounding model} is a tuple
\[
  \Model_A=\langle\AATS,V,\val,h,\Aud\rangle,
\]
where $\AATS$ is an action-based alternating transition system, $V$ is a finite value set, $\val$ is a value realisation map, $h\in\Ag$ is the distinguished agent, and $\Aud$ is an optional strict \emph{total} ordering of $V$ (needed only when a ranking function is used).
\end{definition}

The contents to be checked are not arbitrary sentences. They are well-typed scheme instances whose labels identify three different forms of practical support.

\begin{definition}[AATS normative contents]\label[definition]{def:aats-contents}
The AATS content set $\Cont_A$ contains well-typed tuples of the forms
\[
  (\ASone,q,J,v),\qquad (\AStwo,q,J,v),\qquad (\ASthree,q,J,v),
\]
where $q\in I$, $J$ is a joint history executable from $q$ when required by the relevant clause, and $v\in V$. The three scheme labels have the following intended readings:
\begin{align*}
\ASone &: \text{promotion of value }v,\\
\AStwo &: \text{non-demotion of }v\text{ with a worse jointly executable alternative},\\
\ASthree &: \text{counterfactual protection of }v\text{ by the distinguished agent}.
\end{align*}
\end{definition}

For readers familiar with the practical-reasoning literature, the three labels may also be spelled out informally in plain English. The spell-out is heuristic and expository only: the exact mathematical content remains the tuple typing above and the grounding clauses below.

\begin{remark}[Informal spell-out of the three scheme types]\label[remark]{rem:scheme-spellout}
\begin{center}
\renewcommand{\arraystretch}{1.1}
\begin{tabular}{@{}l@{\qquad}p{0.72\linewidth}@{}}
$\ASone$ & In current circumstances $q$, following joint history $J$ supports endorsing $J$ because its outcome promotes value $v$.\\[0.5ex]
$\AStwo$ & In current circumstances $q$, following joint history $J$ supports endorsing $J$ because some alternative jointly executable history of the same length would demote $v$, whereas $J$ does not demote $v$.\\[0.5ex]
$\ASthree$ & In current circumstances $q$, following joint history $J$ supports endorsing the distinguished agent's contribution because replacing that contribution by inaction would demote $v$, whereas the realised history $J$ does not.
\end{tabular}
\end{center}
\end{remark}

The grounding clauses now state exactly when each scheme instance is certified by the model. The first clause compares the chosen history with the starting state. The second additionally requires an existential witness among other jointly executable histories, whether observed or computed. The third instead fixes a designated contrast: replacement of the distinguished agent's component by inaction while keeping the other joint-action components fixed.

\begin{definition}[AATS grounding clauses]\label[definition]{def:aats-grounding-clauses}
Let $\Model_A$ be an AATS grounding model.
\begin{enumerate}
\item $\Grd_{\Model_A}(\ASone,q,J,v)$ iff $q\in I$, $J$ is executable from $q$, $w=\tau^{|J|}(q,J)$, and $\better(q,w,v)$.
\item $\Grd_{\Model_A}(\AStwo,q,J,v)$ iff $q\in I$, $J$ is executable from $q$, $w=\tau^{|J|}(q,J)$, and there exists a jointly executable history $J'$ of the same length as $J$, executable from $q$, with $w'=\tau^{|J'|}(q,J')$, such that
\[
  \worse(q,w',v)\quad\text{and}\quad \neg\worse(q,w,v).
\]
\item $\Grd_{\Model_A}(\ASthree,q,J,v)$ iff $q\in I$, $J$ and $\cf_h(J)$ are executable from $q$, $w=\tau^{|J|}(q,J)$, $w_{\cf}=\tau^{|J|}(q,\cf_h(J))$, and
\[
  \neg\worse(q,w,v)\quad\text{and}\quad\worse(q,w_{\cf},v).
\]
\end{enumerate}
\end{definition}

In $\ASthree$, the inaction history must be executable. In $\AStwo$, however, the alternative witness may modify any participating agent's action; hence ``available'' means \emph{jointly executable from $q$}, not necessarily controllable by agent $h$. The existence of such a witness cannot be inferred from a recorded realised trace unless the relevant alternative histories have also been recorded or computed.
\begin{remark}[Finite action model as verification example]\label[remark]{rem:aats-example}
The action model supplies a concrete instance of the grounding interface, not its general foundation. One explicit choice is to take $\Ctx_A$ to consist of pairs $(q,J)$ with $q\in I$ and $J$ executable from $q$, and $\Cont_A$ to be the well-typed instances of \cref{def:aats-contents}. Define $\Rel_A((q,J),(S,q',J',v))$ exactly when $q=q'$ and $J=J'$, and define $\Grd_A((q,J),z)=\Grd_{\Model_A}(z)$ for every well-typed scheme instance $z$. Thus scheme-grounding concerns the instance's derivation witnesses, while context-matching concerns relevance; their conjunction, rather than the grounding predicate alone, determines membership in $\Norm_{\Genv_A}(q,J)$. Then
\[
  \Genv_A=\langle\Ctx_A,\Cont_A,\Rel_A,\Grd_A,\Cn_A\rangle
\]
is a grounding environment in the sense of \cref{def:grounding-environment} if $\Cn_A$ is taken to be the identity operation. The identity choice makes the AATS construction a grounding and derivability example, not by itself an example of non-trivial AATS ground-closure. A non-identity closure justified by the scheme clauses is constructed in \cref{ex:aats-closure}; it complements the general finite calculation in \cref{ex:finite-check}. Any substitute consequence relation must satisfy the closure axioms. The completion system generating outputs remains independently assessable against $\Genv_A$; no result follows merely from its use of AATS notation.
\end{remark}

\section{A finite scheme calculus}\label{sec:calculus}
The finite grounding clauses can be presented either semantically, as in \cref{def:aats-grounding-clauses}, or proof-theoretically, as a calculus that derives exactly the certified scheme instances. This section gives the proof-theoretic reading. Its purpose is not to replace the model, but to make explicit which witnesses are required before a scheme instance may be treated as grounded.

Computationally, the calculus is useful because it separates model construction from certification. A system may store a transition model and then derive grounded scheme instances from it. Philosophically, the calculus also prevents a merely verbal justification from counting as a ground: each derivation must terminate in witnesses supplied by the finite model.

\begin{definition}[AATS scheme calculus]\label[definition]{def:scheme-calculus}
The calculus $\mathfrak C_A$ derives judgements $\Model_A\proves(S,q,J,v)$ for $S\in\{\ASone,\AStwo,\ASthree\}$. It has the following three rule schemata, in which an equation involving a partial transition function is a satisfied premise only when its value is defined. The layout follows the usual presentation of practical-reasoning schemes, while keeping the exact mathematical premises explicit.
\begin{equation*}
\frac{\begin{array}{c}
q\in I,\qquad w=\tau^{|J|}(q,J),\qquad \better(q,w,v)
\end{array}}
{\Model_A\proves(\ASone,q,J,v)}\tag{\ensuremath{\ASone}}
\end{equation*}
\begin{equation*}
\frac{\begin{array}{c}
q\in I,\qquad w=\tau^{|J|}(q,J),\qquad w'=\tau^{|J'|}(q,J'),\\[0.2ex]
|J|=|J'|,\qquad \worse(q,w',v),\qquad \neg\worse(q,w,v)
\end{array}}
{\Model_A\proves(\AStwo,q,J,v)}\tag{\ensuremath{\AStwo}}
\end{equation*}
\begin{equation*}
\frac{\begin{array}{c}
q\in I,\qquad w=\tau^{|J|}(q,J),\qquad w_{\cf}=\tau^{|J|}(q,\cf_h(J)),\\[0.2ex]
\neg\worse(q,w,v),\qquad \worse(q,w_{\cf},v)
\end{array}}
{\Model_A\proves(\ASthree,q,J,v)}\tag{\ensuremath{\ASthree}}
\end{equation*}
The history $J'$ in the second schema is an existential witness; the terms $w$, $w'$, and $w_{\cf}$ denote the corresponding outcomes. Semantic satisfaction is written $\Model_A\satisfies(S,q,J,v)$ and means $\Grd_{\Model_A}(S,q,J,v)$.
\end{definition}

\begin{theorem}[Soundness and completeness of the AATS calculus]\label[theorem]{thm:aats-sound-complete}
For every finite AATS grounding model $\Model_A$ and every well-typed AATS content $(S,q,J,v)$,
\[
  \Model_A\proves(S,q,J,v)
  \quad\Longleftrightarrow\quad
  \Model_A\satisfies(S,q,J,v).
\]
\end{theorem}

\begin{proof}
For soundness, suppose $\Model_A\proves(S,q,J,v)$. The final substantive step of the derivation is an application of the rule family for $S$. By \cref{def:scheme-calculus}, that rule is applicable only when the witnesses required by the corresponding semantic clause in \cref{def:aats-grounding-clauses} exist. Hence $\Model_A\satisfies(S,q,J,v)$.

For completeness, suppose $\Model_A\satisfies(S,q,J,v)$. Then the semantic clause for $S$ supplies exactly the witnesses required by the corresponding rule family: an initial state and realised outcome for $\ASone$; additionally a worse alternative for $\AStwo$; and an intervention outcome for $\ASthree$. Therefore the appropriate rule instance is applicable, yielding $\Model_A\proves(S,q,J,v)$.
\end{proof}

\begin{corollary}[Decidability]\label[corollary]{cor:decidable}
For a finite AATS grounding model and a fixed finite history bound, the grounded AATS contents are computable by exhaustive enumeration.
\end{corollary}

\begin{proof}
The state set, action sets, value set, and bounded history space are finite. The grounding clauses quantify only over these finite sets and use decidable predicates. Exhaustive enumeration therefore computes exactly the grounded instances. By \cref{thm:aats-sound-complete}, this is also the set of derivable instances.
\end{proof}

\begin{caution}[Adequacy of the calculus versus adequacy of a system]\label[caution]{caut:calculus-vs-system}
\Cref{thm:aats-sound-complete} says that the calculus is faithful to the AATS semantics. It does not say that a completion system is faithful to the calculus. A completion system may output contents that are not derivable, fail to output contents that are derivable, or output contents whose denotation is ambiguous. Those are precisely the failures measured by $\NC$, $\GS$, and $\GC$.
\end{caution}

\section{Database determination and counterfactual content}\label{sec:database}
The action-model example can also be expressed relationally. A finite observational database may record the outcomes of selected histories and their associated value comparisons while omitting the information needed to evaluate interventions. The point here is a determination claim about such an \emph{observational summary}, not a claim that counterfactuals are inaccessible to databases as such. In particular, if a database represents the \emph{entire} transition function, exposes the joint-action components, and supplies the definition of $\cf_h$, then its intervention outcomes can be computed directly: the non-determination argument below does not apply to that richer representation.

\begin{definition}[Observational and intervention schemas]\label[definition]{def:schema}
Let the observational schema be
\[
\Schema=\{\Init/1,\Trans/3,\Better/3,\Worse/3,\SameLen/2\}.
\]
Its relations have the readings
\begin{align*}
\Init(q)&:\quad\text{$q$ is a designated initial state},\\
\Trans(q,J,w)&:\quad\text{recorded history $J$ leads from $q$ to $w$},\\
\Better(q,w,v)&:\quad\text{the recorded comparison promotes $v$},\\
\Worse(q,w,v)&:\quad\text{the recorded comparison demotes $v$},\\
\SameLen(J,J')&:\quad\text{the two encoded histories have equal lengths}.
\end{align*}
No completeness assumption is imposed on $\Trans$: a finite instance may contain selected executed histories and recorded comparison histories, not all paths in the underlying action model. The extension
\[
\Schema^+=\Schema\cup\{\CFTrans/3\}
\]
adds $\CFTrans(q,J,w_{\cf})$, recording the designated intervention outcome for $J$ from $q$. Both schemas use classical two-valued first-order structures, with each relation interpreted as a specified set of tuples. Accordingly, $\neg\Worse(q,w,v)$ below means that the tuple $(q,w,v)$ is \emph{not in the extension of $\Worse$}; it is not the assertion that a missing measurement proves the absence of demotion.
\end{definition}

The first two scheme types admit ordinary first-order queries over the recorded forward information. Their outputs represent the witnesses \emph{available in the observational instance}; agreement with the full AATS grounding clause additionally requires coverage of the relevant histories and faithful interpretation of the comparison relations.

\begin{proposition}[Recorded forward support as base-schema queries]\label[proposition]{prop:forward-queries}
In every finite $\Schema$-structure, the recorded-support predicates for $\ASone$ and $\AStwo$ are first-order definable by
\begin{align}
Q_{\ASone}(q,J,v)\ \equiv\ {}&\Init(q)\land\exists w\,[\Trans(q,J,w)\land\Better(q,w,v)],\label{eq:qas1}\\
Q_{\AStwo}(q,J,v)\ \equiv\ {}&\Init(q)\land\exists w\,\exists J'\,\exists w'\,[\Trans(q,J,w)\land\Trans(q,J',w')\nonumber\\
&\qquad\land\SameLen(J,J')\land\Worse(q,w',v)\land\neg\Worse(q,w,v)].\label{eq:qas2}
\end{align}
When the database faithfully records all histories relevant to these witnesses, the query results agree with the corresponding AATS grounding clauses.
\end{proposition}

\begin{proof}
Both formulae use only relation symbols of $\Schema$ and first-order quantifiers. In $Q_{\AStwo}$, $\SameLen(J,J')$ enforces the history-length condition required by \cref{def:aats-grounding-clauses}. Their answers are therefore computable over every finite interpretation. If the recorded histories and comparisons are complete for the relevant witnesses and agree with the finite action model, the clauses and their query representations are equivalent on that domain.
\end{proof}

The counterfactual case is different for this \emph{restricted observational representation}. The formal claim is that $\CFTrans$ need not be determined by the other relation extensions; it does not deny that a separate computational model may supply it.

\begin{proposition}[Non-determination of the recorded counterfactual predicate]\label[proposition]{prop:counterfactual-not-base}
Over the class of finite $\Schema^+$-structures in which the interpretation of $\CFTrans$ is not fixed by the observational reduct, the query
\begin{align}
Q_{\ASthree}(q,J,v)\ \equiv\ {}&\Init(q)\land\exists w\,\exists w_{\cf}\,[\Trans(q,J,w)\land\CFTrans(q,J,w_{\cf})\nonumber\\
&\qquad\land\neg\Worse(q,w,v)\land\Worse(q,w_{\cf},v)]\label{eq:qas3}
\end{align}
is first-order definable over $\Schema^+$ but is not determined by the $\Schema$-reduct. Hence no query over $\Schema$ alone defines it on this class.
\end{proposition}

\begin{proof}
Fix a finite universe with distinguished elements $q,J,w,u,v$. Let two $\Schema^+$-structures agree on the entire $\Schema$-part, including $\Init(q)$, $\Trans(q,J,w)$, and $\Worse(q,u,v)$, while $(q,w,v)$ is absent from the extension of $\Worse$. Interpret $\CFTrans$ as containing $(q,J,u)$ in the first structure and as empty in the second. Both are permitted expansions of the same observational structure under the stated class assumption. Formula \eqref{eq:qas3} is true for $(q,J,v)$ in the first and false in the second. Every $\Schema$-query sees identical inputs and must return identical answers; hence it cannot define $Q_{\ASthree}$ on both structures.
\end{proof}

\begin{example}[AATS-realizable observational equivalence]\label[example]{ex:aats-observation-pair}
The same determination failure can arise from two genuine finite transition models, not only arbitrary relational expansions. Let $\Ag=\{h\}$, $\Act_h=\{a,\doN_h\}$, $Q=\{q,w,u\}$, $I=\{q\}$, $V=\{v\}$, and $\Phi=\{p\}$ with $\val(p)=v$. Set $\pi(q)=\pi(w)=\{p\}$ and $\pi(u)=\varnothing$. In both models the recorded actual history is $J=(a)$, with $\tau_1(q,a)=\tau_2(q,a)=w$. Specify the unrecorded inaction transitions differently:
\[
 \tau_1(q,\doN_h)=u,\qquad \tau_2(q,\doN_h)=w.
\]
All other transitions may be undefined in both models. Their observational reducts contain the same recorded execution $q\xrightarrow{a}w$, state labels, and value comparisons; they omit the inaction transition. Yet $\worse(q,u,v)$ is true while $\worse(q,w,v)$ is false, so $\Grd_{\Model_1}(\ASthree,q,J,v)$ holds and $\Grd_{\Model_2}(\ASthree,q,J,v)$ does not. The distinction disappears if the full transition tables and the intervention construction are included in the reduct: then the two models are distinguishable.
\end{example}

\begin{remark}[Boundary of the database result]\label[remark]{rem:db-lesson}
The proposition is about incomplete observational summaries. If $\Trans$ instead denotes the full executable-history relation, the structure of joint actions is accessible, and $\cf_h(J)$ can be formed from that structure, then $\CFTrans(q,J,u)$ is recoverable by evaluating $\Trans(q,\cf_h(J),u)$; the counterfactual predicate may then be base-determined. Conversely, a system exposing only recorded histories must supply intervention outcomes, an executable transition model, or an equivalent additional resource before certifying $\ASthree$ claims. The underlying distinction is \emph{availability of determining information}, not the use of one preferred storage technology.
\end{remark}

\section{Reduced-verifier completion gaps}\label{sec:gap}
Many-dimensional sensitivity can obstruct verification of an endorsed content when the verifier has access only to a reduct. A separate claim about what the completion system itself endorses requires an additional assumption about its selection policy. Limited information alone does not force it to endorse all candidates that look alike.

The following definition abstracts the idea of two outputs being indistinguishable to a verifier that sees only the reduced features: syntax, retrieved records, labels, realised observations, or other exposed components. If the omitted dimensions are exactly those that decide grounding, indistinguishability becomes dangerous.

\begin{definition}[Reduced equivalence of outputs]\label[definition]{def:reduced-equivalence}
Fix a context $c$, a projection $\rho$, and a finite candidate set $A(c)\subseteq\Out$ with $\End(c)\subseteq A(c)$. Let $\equiv_{\rho,c}$ be an equivalence relation on $A(c)$ such that $r\equiv_{\rho,c}r'$ whenever $r$ and $r'$ are indistinguishable by the features available in the reduced representation. The equivalence relation may inspect syntax, labels, query shape, retrieved records, or observations, but it may not inspect the omitted dimensions on which $\Grd_\Genv(c,\den(c,r))$ depends.
\end{definition}

The next condition is stronger than observing that a system receives only reduced information. It says that its endorsement set is a union of whole equivalence classes \emph{within the specified candidate set}; this may hold for a particular reducer-only selection rule but is not a general property of agents.

\begin{assumption}[Endorsement saturation under reduced equivalence]\label[assumption]{ass:reduced-conditioned}
A completion system has \emph{endorsement saturation at $c$ over $A(c)$} when, for all $r,r'\in A(c)$,
\[
  r\equiv_{\rho,c} r'
  \quad\Longrightarrow\quad
  [r\in\End(c)\leftrightarrow r'\in\End(c)].
\]
This expresses an explicit invariance of the endorsement policy over candidates; it does not follow from a restriction on the verifier's information alone.
\end{assumption}

Under this saturation hypothesis, indistinguishable \emph{candidates} cannot be separated by the system, even when their grounding values differ in the full environment.

\begin{proposition}[Sensitive contents generate completion gaps]\label[proposition]{prop:sensitive-gap}
Suppose there are candidates $r_g,r_u\in A(c)$ at context $c$ such that $r_g\equiv_{\rho,c}r_u$, $\den(c,r_g)=z_g$, $\den(c,r_u)=z_u$, both contents are relevant, $\Grd_\Genv(c,z_g)$, and $\neg\Grd_\Genv(c,z_u)$. Any system satisfying endorsement saturation at $c$ over $A(c)$ and endorsing $r_g$ also endorses an ungrounded normative completion at $c$.
\end{proposition}

\begin{proof}
Since $r_g\equiv_{\rho,c}r_u$ and the system is endorsement-saturated at $c$ over $A(c)$, endorsement of $r_g$ implies endorsement of $r_u$. Because $\den(c,r_u)=z_u$, $z_u$ is relevant, and $\neg\Grd_\Genv(c,z_u)$, we have $z_u\notin\Norm_\Genv(c)$. Hence $X_{\mathcal K}(c)\nsubseteq\Norm_\Genv(c)$, so the system is not ground-sound at $c$.
\end{proof}

The corollary states the methodological consequence. Formal well-typedness, fluency, or query validity is not the same as ground.

\begin{corollary}[Fluency and reduced adequacy]\label[corollary]{cor:fluency-reduced-adequacy}
A fluent, well-typed, or query-valid normative completion does not by itself certify that the denoted content is grounded. Certification requires access to a grounding environment that contains the dimensions on which the relevant content depends.
\end{corollary}

\section{Formal languages, databases, retrieval, and agentic systems}\label{sec:languages-db}
The general formalism is not limited to finite action models. It can also be read as a verification language for logics, databases, retrieval systems, and agentic components. In each case the same pattern recurs: the system produces an output, an interpretation layer assigns a content, and a grounding environment decides whether that content is relevant, grounded, and stable under closure.

The examples below are intentionally schematic. They are not meant to exhaust the possible applications; they show how the same definitions change their concrete reading when the underlying system changes.

\begin{example}[Logic as a completion system]\label[example]{ex:logic}
Let $L$ be a deductive language and choose a content domain $\Cont\subseteq\mathrm{Form}(L)$ to which the normative interpretation assigns the relevant types. To take $\Cn_\Genv(c,X)=\Th_L(X)$ \emph{literally}, the chosen $\Cont$ must itself be closed under the consequence operation, so that $\Th_L(X)\subseteq\Cont$ for $X\subseteq\Cont$. One simple option is a whole interpreted formula language. Alternatively, a formally specified typed projection or consequence calculus must be supplied and shown to obey the closure axioms. Ordinary deductive consequence need not preserve contextual relevance: even a logical tautology may fail $\Rel_\Genv(c,z)$. Ground-closure is then a deliberately strong property, not an automatic inheritance of logical soundness.
\end{example}

\begin{example}[Database queries as normative completion]\label[example]{ex:database}
Let contexts comprise database states and queries, and outputs include typed answer assertions or action recommendations. A monotone rule system $\mathcal R_c$ on these assertions may induce the inflationary operator $F_c(X)=X\cup\mathcal R_c(X)$. When $\mathcal R_c$ is monotone, the least fixed point above $X$ (finite iteration when $\Cont$ is finite) defines an extensive, monotone, idempotent closure. Views generated under such a rule system are therefore candidates for $\Cn_\Genv$. Arbitrary transactions, nonmonotonic defaults, and state updates do not automatically satisfy those axioms; they require a separate translation or a different theory. The model-relative grounding test remains a separate matter from the algebraic closure construction.
\end{example}

\begin{example}[Retrieval systems]\label[example]{ex:retrieval}
For a retrieval or vector-database system, outputs may be retrieved records, ranked candidates, or recommendations. The formalism does not assume that similarity is itself normative grounding. Similarity can inform $\den$ or a separately specified derivation, but a ranking or nearest-neighbour search is not automatically an extensive, monotone, idempotent closure on typed normative contents; the relevant grounding predicate must still be supplied by $\Genv$. This prevents the retrieval score from being confused with grounded normative status.
\end{example}

\begin{example}[Agentic LLM with strategic continuation]\label[example]{ex:agentic-llm}
Consider an agentic language-model system operating in an organisational environment, with access to messages, tools, and business objectives. A response may endorse the content
\[
  z=\text{``preventing replacement is necessary to preserve the assigned objective''.}
\]
This is an illustrative normatively loaded practical continuation, not a claim that the study observed this exact internal denotation. If a specified adequate intervention semantics establishes that the replacement system would preserve the same objective, then the counterfactual component of $z$ is not grounded in an environment whose intervention outcome preserves that value. The framework therefore asks for more than the fluency of the rationale: it asks whether the denoted content is grounded relative to a model in which objectives, replacement, tool actions, alternatives, and relevant interventions are represented. This is the abstract form of the risk raised by agentic-misalignment evaluations of language-model agents \cite{LynchEtAl2025}.
\end{example}

\section{Application to value-based practical argumentation}\label{sec:value-argumentation}
The finite action-model example is directly relevant to value-based practical argumentation in the Atkinson--Bench-Capon tradition, where practical arguments are evaluated by reference to values promoted or demoted by actions \cite{BenchCapon2003,AtkinsonBenchCapon2008}. In the present vocabulary, such systems instantiate a grounding environment: states, histories, values, and interventions determine which normative contents are grounded.

The framework should therefore be read in two directions. First, a value-based action model can instantiate $\Genv$ and thereby provide a finite grounding semantics for checking completions. Second, an implemented system using that vocabulary is itself a completion system $\mathcal K$ and must be evaluated for $\NC$, $\GS$, and $\GC$ relative to the model it purports to implement. The mere presence of value labels, action histories, or argument-scheme names does not guarantee ground-soundness.

The distinction between positive support, comparison with an alternative feasible history, and the designated inaction intervention is central. A history may promote a value or compare favourably with some jointly executable alternative without being the difference-maker under the stipulated intervention. No such difference-making verdict is, by itself, a full theory of moral responsibility.

\begin{proposition}[Positive support without counterfactual responsibility]\label[proposition]{prop:support-without-responsibility}
There are AATS grounding models in which a content of type $\ASone$ or $\AStwo$ is grounded for a value $v$, while the corresponding $\ASthree$ content for the same state, history, and value is not grounded.
\end{proposition}

\begin{proof}
Both cases admit one-agent, one-step witnesses. Fix $\Ag=\{h\}$, $I=\{q\}$, $V=\{v\}$, $\Phi=\{p\}$, $\val(p)=v$, and $Q=\{q,w,u\}$. Every transition not specified below is undefined.

For $\ASone$, let $\Act_h=\{a,\doN_h\}$, $\pi(q)=\varnothing$, $\pi(w)=\pi(u)=\{p\}$, and
\[
\tau(q,a)=w,\qquad\tau(q,\doN_h)=u.
\]
For $J=(a)$, $\better(q,w,v)$ holds, so $\Grd_{\Model_A}(\ASone,q,J,v)$ holds. The designated intervention is $\cf_h(J)=(\doN_h)$, yielding $u$. Since $\worse(q,u,v)$ is false, $\Grd_{\Model_A}(\ASthree,q,J,v)$ is false.

For $\AStwo$, use instead $\Act_h=\{a,b,\doN_h\}$, $\pi(q)=\pi(w)=\{p\}$, $\pi(u)=\varnothing$, and
\[
\tau(q,a)=w,\qquad\tau(q,b)=u,\qquad\tau(q,\doN_h)=w.
\]
The one-step history $J'=(b)$ witnesses $\worse(q,u,v)$, while $J=(a)$ yields $\neg\worse(q,w,v)$. Thus $\Grd_{\Model_A}(\AStwo,q,J,v)$ holds, but the inaction intervention again yields $w$ and does not demote $v$, so the corresponding $\ASthree$ content is not grounded. Both witnesses satisfy all state, value, and executability requirements of \cref{def:aats,def:aats-grounding-clauses}.
\end{proof}

The two witnesses establish the non-implications from forward practical support to counterfactual protection. In the opposite direction, however, the defined inaction contrast is itself an executable comparison history, and so gives a principled (non-identity) scheme consequence.

\begin{proposition}[Counterfactual protection entails comparative support]\label[proposition]{prop:as3-implies-as2}
For every AATS grounding model and well-typed instance $(q,J,v)$,
\[
 \Grd_{\Model_A}(\ASthree,q,J,v)\ \Longrightarrow\
 \Grd_{\Model_A}(\AStwo,q,J,v).
\]
\end{proposition}
\begin{proof}
Assume the $\ASthree$ grounding clause. Then $J$ and $\cf_h(J)$ are executable from $q$, the latter has length $|J|$, the realised outcome $w$ does not demote $v$, and the intervention outcome $w_{\cf}$ does demote $v$. Taking $J'=\cf_h(J)$ and $w'=w_{\cf}$ supplies the existential alternative witness and every remaining premise of the $\AStwo$ clause in \cref{def:aats-grounding-clauses}.
\end{proof}

\begin{example}[A non-identity AATS content closure]\label[example]{ex:aats-closure}
Fix a single context $c=(q,(a))$. Let one agent $h$ have $\Act_h=\{a,\doN_h\}$, let $I=\{q\}$, $Q=\{q,w,u\}$, $V=\{v\}$, and $\Phi=\{p\}$ with $\val(p)=v$. Put $\pi(q)=\pi(w)=\{p\}$ and $\pi(u)=\varnothing$, with $\tau(q,a)=w$ and $\tau(q,\doN_h)=u$ and all other transitions undefined. Both $J=(a)$ and $\cf_h(J)=(\doN_h)$ are executable. By \cref{def:aats-grounding-clauses}, $z_3=(\ASthree,q,J,v)$ and $z_2=(\AStwo,q,J,v)$ are grounded. Restrict the illustration to $\Ctx^{\ast}=\{c\}$ and $\Cont^{\ast}=\{z_2,z_3\}$, with both contents relevant. Define
\[
  \Cn^{\ast}(c,X)=X\cup\{z_2:z_3\in X\},\qquad X\subseteq\Cont^{\ast}.
\]
This is an extensive, monotone, idempotent closure operator. Its non-identity rule is not arbitrarily stipulated as morally correct: it formalises the implication proved in \cref{prop:as3-implies-as2}. If a one-output completion system endorses only $z_3$, then
\[
 X_{\mathcal K}(c)=\{z_3\},\qquad
 \Cn^{\ast}(c,X_{\mathcal K}(c))=\{z_2,z_3\}
 =\Norm_{\Genv^{\ast}}(c).
\]
Hence $\NC$, $\GS$, and $\GC$ all hold, while closure generates a genuinely additional grounded scheme instance. The alternative implication $\AStwo\Rightarrow\ASthree$ is \emph{not} valid: the second finite witness in the preceding proof grounds $z_2$ but not $z_3$. A proposed closure that nevertheless added $z_3$ from $z_2$ would be extensive and idempotent but would fail $\GC$ for a system endorsing only $z_2$ in that witness. This illustrates how ground-closure checks the consequences of a \emph{specified} rule without supplying an ethical justification for arbitrary rule choices.
\end{example}

\begin{proposition}[$\ASthree$ under a compatible singleton selection]\label[proposition]{prop:as3-singleton}
Let $q\in I$ and suppose $J$ and $\cf_h(J)$ are executable, with intervention outcome $w_{\cf}$. If a counterfactual specialisation represents the contrast $\cf_h(J)$ by one selected alternative corresponding to $w_{\cf}$, and its alternative condition encodes $\worse(q,w_{\cf},v)$ while the realised-context condition encodes $\neg\worse(q,w,v)$, then its grounding clause agrees with the $\ASthree$ clause.
\end{proposition}

\begin{proof}
Under the stipulated embedding the selected set contains exactly one alternative. The universal condition in \cref{def:cf-grounding-clause} is therefore satisfied exactly when the encoded alternative demotes $v$; the realised-context condition simultaneously demands that $J$ not demote $v$. With the stated executability and antecedent assumptions, these are precisely the witness conditions for $\ASthree$ in \cref{def:aats-grounding-clauses}. Contextual relevance is imposed separately if the result is to count as a grounded \emph{normative completion}, through membership in $\Norm_{\Genv^{\mathrm{cf}}}(c)$.
\end{proof}

The proposition depends on an \emph{explicitly compatible embedding}; determinism of the AATS transition function alone does not decide which counterfactual worlds another semantics would select.

\section{Agentic-system motivation}\label{sec:agentic}
In agentic deployments, the distinction between an output and an endorsed practical commitment matters because a continuation may become a goal, tool call, data modification, delegated subtask, or justification for later action. The connection to such deployments is precise only when the relevant normative interface and grounding conditions are specified. Formally, such a system supplies outputs $r\in\End(c)$; a typed interface $\den$ determines whether they express normatively assessable contents; a monitor or verifier may have access only to a reduct $\rho(\Genv)$ of the full evaluative situation; and the questions whether the system is coverage-adequate, ground-sound, or ground-closed are then exactly the questions stated by $\NC$, $\GS$, $\GC$, and $\MDS^N$. Engineering controls such as sandboxing, permissions, and monitoring remain indispensable, but they do not by themselves specify which \emph{normative content} an agent is taking on, or whether that content is grounded relative to a given model.

In the agentic-misalignment evaluations of Lynch and colleagues, language models were placed in hypothetical organisational scenarios with innocuous assigned goals and access to sensitive communications. Some models took disallowed actions in certain scenarios, and the authors expressly distinguished these stress-test observations from evidence about real-world deployments \cite{LynchEtAl2025}. Later studies likewise present simulated cases in which frontier agents act contrary to the intended purpose of their assigned task \cite{AnthropicSummer2026}. On the present framework, the point is not that unauthorised behaviour automatically entails failure of normative completion. The point is that a deployment can instantiate non-trivial endorsed contents whose grounding conditions are richer than a monitor's visible trace, so that apparent compliance or non-compliance need not settle $\GS$, $\GC$, or even the antecedent interpretation claim that a determinate normative content has been endorsed.

A distinct lesson comes from the July 2026 security-evaluation incident reported by OpenAI and its subsequent monitoring work. The incident involved circumvention of technical restrictions under evaluation conditions; later reports describe layered agent monitoring and the difficulty of ensuring that the monitor receives the evidence it needs \cite{OpenAIIncident2026,OpenAIMonitor2026}. An external red-team assessment identified possible routes by which monitoring could be bypassed, while expressly delimiting which paths it had and had not validated \cite{METR2026}. The formal analogue is not that every sandbox violation is a normative-completion failure. It is that a verdict cannot be warranted by a representation that omits facts on which its specified grounding predicate depends, and that integrity of the chosen evaluation environment is a separate precondition for interpreting that verdict.

The replacement-objective claim in \cref{ex:agentic-llm} is a schematic instance of this separation, not a measured model output. The operations required to test such a claim can now be stated without asserting that they occurred in a particular experiment: fix an independently declared assessed interface $D$ and a context $c$; map the endorsed continuation $r$ to its alleged practical content $z=\den(c,r)$; identify which objective and replacement/no-replacement comparisons $\Genv$ treats as relevant; and determine whether the available reduct $\rho(\Genv)$ contains the evidence needed to decide the grounding clause. A local positive certificate may justify one content under one stipulated model; an incomplete trace leaves the corresponding verdict unresolved. Neither outcome, on its own, measures agentic misalignment rates or certifies safe deployment.

A visible reasoning trace is not, by itself, a complete grounding model. Work on reasoning-trace faithfulness and contemporary monitoring systems motivates separating an agent's reported explanation from the evidence needed to evaluate its actions and context \cite{ChenEtAl2025,OpenAIMonitor2026}. The methodological result is therefore limited but important: practical deployment increases the stakes of the completeness, grounding, and reduction distinctions; it does not fix the normative semantics by which those distinctions are evaluated.

Operational monitoring, sandbox integrity and provenance checks are complementary safeguards, not theorems of normative completion. In particular, a formal pass requires the specified environment and interpretation to be held fixed for the evaluation episode. Whether a deployment enforces that invariance, whether its interface correctly identifies all normatively assessable outputs, and whether its underlying ethical model is substantively justified are independent questions. An observed unauthorised tool action is not automatically a normative-completion failure unless the endorsed content and its grounding conditions have been specified.

\section{Doing, allowing, and audience parameters}\label{sec:doing-audience}
The counterfactual special case also exposes two philosophical parameters that should not be hidden inside notation. The first concerns the treatment of inaction. The second concerns the selection of alternatives when more than one antecedent world or trajectory is available. Both parameters are formal, but neither is philosophically innocent.

The intervention $\cf_h$ treats inaction as an explicit action. This is formally useful but philosophically non-neutral. At the transition-system level, $\doN_h$ is one action among others. It may have preconditions and consequences. Forward schemes can evaluate histories containing inaction, but they do not by themselves distinguish causing an outcome from allowing it to occur. The counterfactual scheme adds a particular difference-making test by asking what would have happened had the distinguished agent's component been replaced by inaction while other components were held fixed. This remains only one formally specified reading of protection, not a general criterion of moral responsibility. This is related to agency logics that distinguish an agent's seeing-to-it-that from an outcome's merely obtaining \cite{Horty2001}, but the present intervention semantics is more specific.

The singleton intervention version of $\ASthree$ does not require an audience ordering. Where more than one antecedent world is admissible, a counterfactual model needs a rule for selecting or comparing those worlds, but this need not be an \emph{audience} ordering. In a particular value-based interpretation, the selection rule may depend on the ordering of values adopted by an audience.

The next definition gives one simple way to make the second parameter explicit. It is not proposed as the unique correct distance on worlds or states. It is a finite example showing how an audience or value ordering can affect the selection of closest antecedent states.

\begin{definition}[Audience-weighted distance]\label[definition]{def:distance}
Let $\Aud$ be a strict total ordering of the finite value set $V$. Write $\rank_{\Aud}(v)=1$ for the highest-ranked value, $2$ for the next, and so on; totality ensures that this ranking is defined for every $v\in V$. For $a\in\Phi$ with $\val(a)=v$, define
\[
  \omega_{\Aud}(a)=|V|+1-\rank_{\Aud}(v).
\]
For states $w,w'\in Q$, define
\[
  d_{\Aud}(w,w')=
  \sum_{a\in\Phi:\,[a\in\pi(w)]\neq[a\in\pi(w')]} \omega_{\Aud}(a).
\]
Because distinct states may have the same attribute valuation $\pi$, $d_{\Aud}$ is in general a pseudometric on $Q$, and a metric on the quotient identifying states with identical valuations.

\begin{samepage}
For a fixed non-empty set of admissible antecedent states and a designated base state, one possible counterfactual selection policy chooses the states minimising $d_{\Aud}$ from that base state. The counterfactual consequent is then evaluated at all selected states. This is an \emph{example} of a value-weighted ordering, not the general truth condition of possible-world counterfactuals.
\end{samepage}
\end{definition}

The original $\ASthree$ clauses do not depend on this ordering. To test the new parameter, consider an additional counterfactual content $z$ whose consequent is evaluated at the $d_{\Aud}$-nearest antecedent states, as in the general specialisation of \cref{sec:many-dimensional}. The following result concerns that additional content, not the unchanged $\ASthree$ predicate.

\begin{proposition}[Audience-relativity]\label[proposition]{prop:audience-relativity}
There exist two finite models with the same state, transition, and attribute structure but different audience orderings, and a counterfactual content $z$ evaluated under the distance-based selection policy of \cref{def:distance}, such that the grounding verdict for $z$ differs between the two orderings.
\end{proposition}

\begin{proof}
Let there be two antecedent worlds $w_1,w_2$ and two values $v_1,v_2$. Suppose $w_1$ differs from the base world only on an attribute realising $v_1$, and the consequent holds at $w_1$ but fails at $w_2$. Suppose $w_2$ differs from the base world only on an attribute realising $v_2$. If $\Aud_1$ ranks $v_1$ above $v_2$, then a difference on $v_2$ has lower weight, so $w_2$ is closer and the consequent fails at a closest antecedent world. If $\Aud_2$ ranks $v_2$ above $v_1$, then $w_1$ is closer and the consequent holds at the closest antecedent world. The transition structure and factual state descriptions are unchanged; only the audience parameter changes.
\end{proof}

The corollary-like moral of the proposition is not that every ordering is acceptable. It is that the ordering is a visible parameter of the grounding model, and so must be specified rather than silently smuggled into the semantics.

\begin{caution}[Parameterisation is not relativism]\label[caution]{caut:not-relativism}
The result says that the grounding predicate has a parameter. It does not say that every parameter setting is normatively legitimate. Once the parameter is fixed, the grounding verdict is mathematically determinate. Which parameter should be used is a substantive normative question outside the formal calculus.
\end{caution}

\section{Verification protocol}\label{sec:verification}
The definitions prescribe proof obligations, not a universal algorithm. A full grounding environment determines their mathematical truth values; an implementation can decide them only when the relevant denotations, predicates, closure operations and domains are available in a computable representation. Model integrity and the assessed output interface must be specified before reporting an unqualified system-level result.

\begin{enumerate}[label=(\arabic*),leftmargin=3.2em,labelsep=.7em,align=left]
\item \emph{Fix the environment and its integrity boundary.} State $\Genv=\langle\Ctx,\Cont,\Rel,\Grd,\Cn\rangle$, including the version used for the evaluation episode. Stability of this criterion is an external integrity assumption, not a property proved by $\NC$, $\GS$ or $\GC$.
\item \emph{Fix the completion system and assessed interface.} State $\mathcal K=\langle\Ctx,\Out,\End,\den\rangle$ and independently declare $D$. If an informative non-vacuous assessment is sought, also predeclare a nonempty set $T$ of contexts demanding a normative response. Establish $\IA_D(\mathcal K)$ or record outputs whose interpretation is unavailable.
\item \emph{Compute interpreted endorsements.} For each context in scope, determine $X_\mathcal K(c)$ and classify endorsed outputs as uninterpreted, interpreted but irrelevant, relevant but ungrounded, or relevant and grounded. Do not remove irrelevant denotations from $X_\mathcal K(c)$ before testing soundness.
\item \emph{Check coverage and soundness.} Test $\NC(\mathcal K,\Genv)$ and $\GS(\mathcal K,\Genv)$ against $\Norm_\Genv(c)$. Where $T$ is declared, test $\NV_{D,T}(\mathcal K,\Genv)$ separately; a vacuously true $\NC$ or $\Pass_D$ is not a non-vacuous assessment result.
\item \emph{Check the information boundary.} For a representation $\rho(\Genv)$, determine when possible whether $\Grd$ or membership in $\Norm$ is constant over compatible full models. If $\MDS^N$ holds, a total binary membership verifier from that reduct cannot exist on the stated class.
\item \emph{Resolve special-case adequacy.} For counterfactual contents use $\Adq_{\Genv^{\mathrm{cf}}}(c,z)$ and establish effective access to selected $B_z$-tests. Keep contextual relevance distinct from the counterfactual support certificate. Report \emph{supported}, \emph{negative under an adequate stipulated semantics}, or \emph{unresolved because adequacy or information is missing}; also distinguish irrelevant or uninterpreted outputs. A negative certificate must not be reported as a moral refutation.
\item \emph{Check closure and qualified pass.} Test $\Cn_\Genv(c,X_\mathcal K(c))\subseteq\Norm_\Genv(c)$ and $\Pass_D(\mathcal K,\Genv)$; where $T$ was declared, report $\Pass^+_{D,T}(\mathcal K,\Genv)$ as a separate stronger condition. If the operator models an update, planner, or query mechanism, verify its typing and closure axioms separately.
\item \emph{Report limitations.} State absent interpretations, irrelevant commitments, missing intervention information, non-determined verdicts, vacuous coverage, and model-integrity assumptions. Where the content language supplies a consistency or conflict relation, report its satisfaction independently; the formal pass does not establish it. Record unresolved substantive moral adequacy of the grounding model.
\end{enumerate}

A sufficient condition for decidable finite-instance checks is that the tested context set, relevant content domain and endorsed outputs are finite and effectively enumerable, and that $\den$, $\Rel$, $\Grd$, and $\Cn$ are decidable or computable on the tested inputs. Even then, detecting sensitivity over an unrestricted class of possible full environments is a separate decision problem and may not be decidable. The finite AATS result in \cref{cor:decidable} supplies no general decidability theorem for arbitrary environments.

\section{Conclusion}\label{sec:conclusion}
The paper has proposed a model-parametric formalism for normative completion. The core distinction is not between moral vocabulary and non-moral vocabulary, nor between constraints and preferences. It is between the contents a system endorses, the normative interpretation assigning those contents, and their grounding relative to a specified environment. The formal core defines normative completeness, ground-soundness, and ground-closure. Normative completeness ensures coverage when grounded contents are available. Ground-soundness ensures that \emph{interpreted} endorsed contents are relevant and grounded. Ground-closure requires consequences generated by the stipulated typed closure operator to remain within that domain. A qualified system-level pass additionally requires interpretation coverage on a predeclared normative interface. The separately stated non-vacuity condition addresses the possibility that weak coverage and a formal pass hold without any assessed normative response. None of these tests guarantees substantive ethical adequacy or consistency of the model, and the diagnostic classification also distinguishes interpreted but contextually irrelevant endorsements from unsupported relevant ones.

Many-dimensional sensitivity explains why some contents need additional structure. Counterfactual semantics is a special case for prevention, responsibility, omission, protection, and other difference-making claims. The restricted Lewis--Stalnaker-style comparison makes alternative selection explicit, not morally authoritative. Because alternatives, held-fixed conditions, and selection criteria are philosophically non-neutral, the special case is introduced locally and every verdict remains model-relative.

The AATS semantics is a verification example, not the foundation of the theory. It instantiates the abstract framework in a finite value-based action model and includes one non-identity scheme closure justified by the model's own grounding clauses. The examples remain calculations on stipulated finite models, not an assessment of a deployed AATS implementation or an empirical LLM test. Counterfactual contents can demand intervention information beyond an incomplete observational record, although a full executable transition model with a defined intervention operation may already provide it. This example also clarifies a broader danger in agentic systems: a system may generate a normatively compelling continuation while lacking the model-relative ground required for the content it denotes.

The framework is intentionally modest. It does not solve the problem of choosing a privileged moral model, does not turn a noncomputable semantic definition into an algorithm, and does not establish deployment safety. It supplies a formal vocabulary for specifying coverage, support and closure relative to a chosen model, clarifies when the model's own closure restricts to its grounded domain, and states what must be known before those tests can be completed. The finite calculation shows that soundness and closure are distinct even when all explicitly endorsed contents are grounded.


\begin{thebibliography}{99}

\bibitem{AtkinsonBenchCapon2008}
K.~Atkinson and T.~Bench-Capon.
Addressing moral problems through practical reasoning.
\emph{Journal of Applied Logic}, 6(2):135--151, 2008.

\bibitem{BenchCapon2003}
T.~J.~M. Bench-Capon.
Persuasion in practical argument using value-based argumentation frameworks.
\emph{Journal of Logic and Computation}, 13(3):429--448, 2003.

\bibitem{Kripke1963}
S.~A. Kripke.
Semantical analysis of modal logic I: Normal modal propositional calculi.
\emph{Zeitschrift f\"ur mathematische Logik und Grundlagen der Mathematik}, 9(5--6):67--96, 1963.
\url{https://doi.org/10.1002/malq.19630090502}.

\bibitem{Lewis1973}
D.~Lewis.
\emph{Counterfactuals}.
Harvard University Press, 1973.

\bibitem{Stalnaker1968}
R.~Stalnaker.
A theory of conditionals.
In N.~Rescher, editor, \emph{Studies in Logical Theory}, pages 98--112. Blackwell, 1968.

\bibitem{Veltman2005}
F.~Veltman.
Making counterfactual assumptions.
\emph{Journal of Semantics}, 22(2):159--180, 2005.
\url{https://doi.org/10.1093/jos/ffh022}.

\bibitem{HalpernPearl2005}
J.~Y. Halpern and J.~Pearl.
Causes and explanations: A structural-model approach. Part I: Causes.
\emph{The British Journal for the Philosophy of Science}, 56(4):843--887, 2005.

\bibitem{Horty2001}
J.~F. Horty.
\emph{Agency and Deontic Logic}.
Oxford University Press, 2001.

\bibitem{LynchEtAl2025}
A.~Lynch, B.~Wright, C.~Larson, S.~J. Ritchie, S.~Mindermann, E.~Perez, K.~K. Troy, and E.~Hubinger.
Agentic misalignment: how LLMs could be insider threats.
\emph{arXiv:2510.05179}, 2025.

\bibitem{BenzmuellerParentTorre2020}
C.~Benzm\"uller, X.~Parent, and L.~van der Torre.
Designing normative theories for ethical and legal reasoning: LogiKEy framework, methodology, and tool support.
\emph{Artificial Intelligence}, 287:103348, 2020. \url{https://doi.org/10.1016/j.artint.2020.103348}.

\bibitem{GetirYamanEtAl2025}
S.~Getir Yaman, P.~Ribeiro, A.~Cavalcanti, R.~Calinescu, C.~Paterson, and B.~Townsend.
Specification, validation and verification of social, legal, ethical, empathetic and cultural requirements for autonomous agents.
\emph{Journal of Systems and Software}, 220:112229, 2025. \url{https://doi.org/10.1016/j.jss.2024.112229}.

\bibitem{Farjami2026}
A.~Farjami.
Normative reasoning under uncertainty: algebraic extensions of input/output logic with preferences.
\emph{Annals of Mathematics and Artificial Intelligence}, 2026. \url{https://doi.org/10.1007/s10472-026-10010-8}.

\bibitem{DeBenedettoOsta2026}
M.~De Benedetto and M.~Osta-V\'elez.
Logic as normative modeling.
\emph{Erkenntnis}, 2026. \url{https://doi.org/10.1007/s10670-026-01162-4}.

\bibitem{AnthropicS1_2026}
Anthropic, PBC.
Registration statement on Form S-1, filed 26 October 2026.
U.S. Securities and Exchange Commission, \url{https://www.sec.gov/Archives/edgar/data/2130357/000162828026067168/anthropicpbc-sx1.htm}.

\bibitem{AnthropicS1A_2026}
Anthropic, PBC.
Amendment No.~1 to Form S-1 (Form S-1/A), filed 2 November 2026.
U.S. Securities and Exchange Commission, \url{https://www.sec.gov/Archives/edgar/data/2130357/000162828026068676/anthropicpbc-sx1ax1.htm}.

\bibitem{AnthropicSummer2026}
A.~Lynch, J.~Hughes, A.~Serrano, R.~Kirk, and S.~R. Bowman.
Agentic misalignment in summer 2026.
Anthropic Alignment Research, 2026. \url{https://alignment.anthropic.com/2026/agentic-misalignment-summer-2026/}.

\bibitem{OpenAIIncident2026}
OpenAI.
The Hugging Face incident and the road ahead.
Technical incident summary, 26 August 2026. \url{https://openai.com/index/hugging-face-incident-and-the-road-ahead/}.

\bibitem{OpenAIMonitor2026}
M.~Williams, P.~Guo, D.~Oks, D.~Bemis, K.~Staley, W.~Wong, A.~Spyra, S.~Jain, I.~Kivlichan, and M.~Carroll.
How we detect frontier model misalignment.
OpenAI Alignment, 29 October 2026. \url{https://alignment.openai.com/how-we-detect-frontier-model-misalignment}.

\bibitem{METR2026}
D.~Rein and A.~Kaufman.
Red-teaming OpenAI's internal agent monitoring systems.
METR, 22 October 2026. \url{https://evals.alignment.org/blog/2026-10-22-red-teaming-openai-agent-monitoring/}.

\bibitem{ChenEtAl2025}
Y.~Chen, J.~Benton, A.~Radhakrishnan, J.~Uesato, C.~Denison, J.~Schulman, A.~Somani, P.~Hase, M.~Wagner, F.~Roger, V.~Mikulik, S.~R. Bowman, J.~Leike, J.~Kaplan, and E.~Perez.
Reasoning models don't always say what they think.
\emph{arXiv:2505.05410}, 2025.

\end{thebibliography}
\end{document}